\documentclass[12pt,a4paper]{article}

\usepackage[margin=1in]{geometry}
\usepackage[T1]{fontenc}
\usepackage[english]{babel}
\usepackage{setspace}
\usepackage{microtype}
\usepackage{xurl}

\usepackage{amsmath,amssymb,amsfonts}
\usepackage{bm}
\usepackage{chemformula}
\usepackage{latexsym}

\usepackage{graphicx}
\usepackage{float}
\usepackage{placeins}
\usepackage{booktabs}
\usepackage{array}
\usepackage{longtable}
\usepackage{tabularx}
\usepackage{adjustbox}
\usepackage{dcolumn}
\usepackage{multirow}
\usepackage{subcaption}
\usepackage{psfrag}

\graphicspath{{figures/}}

\usepackage[dvipsnames]{xcolor}
\usepackage{tikz}
\usetikzlibrary{calc}
\usetikzlibrary{decorations.pathmorphing}

\usepackage[normalem]{ulem}
\usepackage{soul}
\usepackage[most]{tcolorbox}

\definecolor{authorred}{HTML}{B2182B}

\usepackage{enumitem}

\usepackage[numbers,super,sort&compress]{natbib}

\usepackage{xr-hyper}
\usepackage[hidelinks]{hyperref}
\usepackage{orcidlink}

\usepackage{lineno}

\title{\sffamily\bfseries  
Multi-objective molecular inverse design through weighted
and autonomous preference optimization}

\author{%
\parbox{0.95\textwidth}{%
\centering
\large\sffamily
Andrew Salij,$^{1,2}$*
Taylor A. Cole,$^{1,3}$
Megan C. Davis,$^{1}$
R. Seaton Ullberg,$^{1}$
Ryan C. Fortenberry,$^{3}$
Edward F. Holby,$^{1}$
Christopher J. Snyder,$^{4}$\\
Ivana Matanovic,$^{1}$
Cristina Garcia Cardona,$^{5}$*
Wilton J. M. Kort-Kamp,$^{1,6}$*\\[1em]
\normalsize\normalfont\itshape
$^{1}$Theoretical Division, Los Alamos National Laboratory,
Los Alamos, NM 87545, USA.\\
$^{2}$Emerging Technologies Division, MITRE Corporation,
McLean, VA 22012, USA.\\
$^{3}$Department of Chemistry and Biochemistry,
The University of Mississippi, Oxford, MS 38677, USA.\\
$^{4}$Weapon Stockpile Modernization Division,
Los Alamos National Laboratory, Los Alamos, NM 87545, USA.\\
$^{5}$Computing, Algorithms, and Inference Division,
Los Alamos National Laboratory, Los Alamos, NM 87545, USA.\\
$^{6}$Center for Integrated Nanotechnologies,
Los Alamos National Laboratory, Los Alamos, NM 87545, USA.\\[1em]
\normalsize\normalfont
*Correspondence: andrewsalij@andrewsalij.com;
cgarciac@lanl.gov; kortkamp@lanl.gov
}%
}

\date{}

\begin{document}

\maketitle

\begin{abstract}
We introduce a framework for generative molecular inverse design that uses weighted preferences to balance competing properties. The weights control how molecular comparisons are combined for direct preference optimization, translating design priorities into a training signal. This allows the model to pursue several desired properties while limiting losses in one as another improves. We demonstrate that weighted preferences steer generated property distributions while mitigating the loss of molecular uniqueness associated with more restrictive objectives across drug-like molecules, carbon dioxide-binding compounds, and energetic materials systems. We further show that preference weights can be updated autonomously in response to specified property targets, allowing the balance between objectives to change during training. These results establish structured preference optimization as a powerful approach for translating multiobjective molecular design requirements into generative models and directing them to favor molecules with preferred combinations of properties.
\end{abstract}


\section{Introduction}
Advances in machine learning have expanded the possibilities for molecular and materials discovery, enabling models to predict physical properties and propose chemical structures with desired characteristics.~\cite{madika2025artificial} These capabilities support applications ranging from drug discovery~\cite{gawehn2016deep} to catalysis,~\cite{ruili2026} where the number of possible candidates makes exhaustive screening impractical. Even databases of accessible compounds now contain billions of molecules,~\cite{tingle2023zinc} representing only part of the chemical space available for exploration. Generative models provide a means of navigating this space by learning patterns of molecular structure from chemical datasets. However, their value for discovery depends on their ability to satisfy several requirements simultaneously. Functional performance, synthetic accessibility, and structural characteristics can favor different candidates, making multi-objective optimization central to the design process.~\cite{gunantara2018review,xu2025multi} Directing generation towards one property can therefore alter other properties or concentrate outputs within a narrow class of molecules. Translating competing scientific requirements into training signals that retain a useful range of candidates remains a central challenge.

Chemical language models (CLMs) have introduced a flexible approach to this problem by representing molecular structures as sequences of chemical tokens. Representations such as SMILES,~\cite{weininger1988smiles} GroupSELFIES,~\cite{cheng2023group} and SAFE~\cite{noutahi2024gotta} connect molecular graphs to sequence-based learning, allowing generative models to propose structures from the patterns learned during training. Developments including MolGPT,~\cite{bagal2021molgpt} GenMol,~\cite{lee2025genmol} and MIST,~\cite{wadell2025scaling} illustrate the growing capabilities of molecular generation and the range of modeling strategies available. Dedicated CLMs learn directly from chemical representations, while natural-language large language models provide a complementary route to chemical tasks.~\cite{liao2024words, rothfarb2026} In both settings, adapting a pretrained model to a particular discovery objective requires more than generating valid molecular strings. Supervised fine-tuning (SFT) can concentrate generation around an application-specific dataset, but its training signal is determined by the examples supplied.~\cite{salij2026generative} Further adaptation is needed to express preferences among candidate molecules and direct generation according to their evaluated properties.

Reinforcement learning (RL) provides a mechanism to tune generated outputs to better satisfy task-specific objectives. Following pretraining and SFT, a model can be updated using feedback that favors outputs satisfying the desired criteria, a strategy established in language-model alignment.~\cite{ouyang2022training,wang2024reinforcement} Policy optimization methods, including trust region policy optimization~\cite{schulman2015trust} and proximal policy optimization,~\cite{schulman2017proximal} supply algorithms for learning from such feedback. Recent studies have applied RL to natural-language models for chemistry~\cite{li2026agentic,zhang2025reasoning} and to dedicated molecular generators.~\cite{thomas2025reinforce,ye2024novo} Frameworks such as ACEGEN,~\cite{bou2024acegen} MolOrgGPT~\cite{pardo2026molorggpt} and RLMolLM~\cite{lin2025rlmollm} further demonstrate the use of property-based rewards to guide molecular generation. However, the behavior of the resulting model depends on how these rewards are constructed and how policy updates are implemented.~\cite{engstrom2019implementation,shengyi2022the37implementation} When several properties are combined into one scalar score, their relative scales and the form of the combination determine which trade-offs are favored. A score that improves during training may consequently conceal changes in other characteristics needed for the intended application.

\begin{figure}[!t]
\centering
\includegraphics[width=0.95\linewidth,trim=0 25bp 0 0,clip]{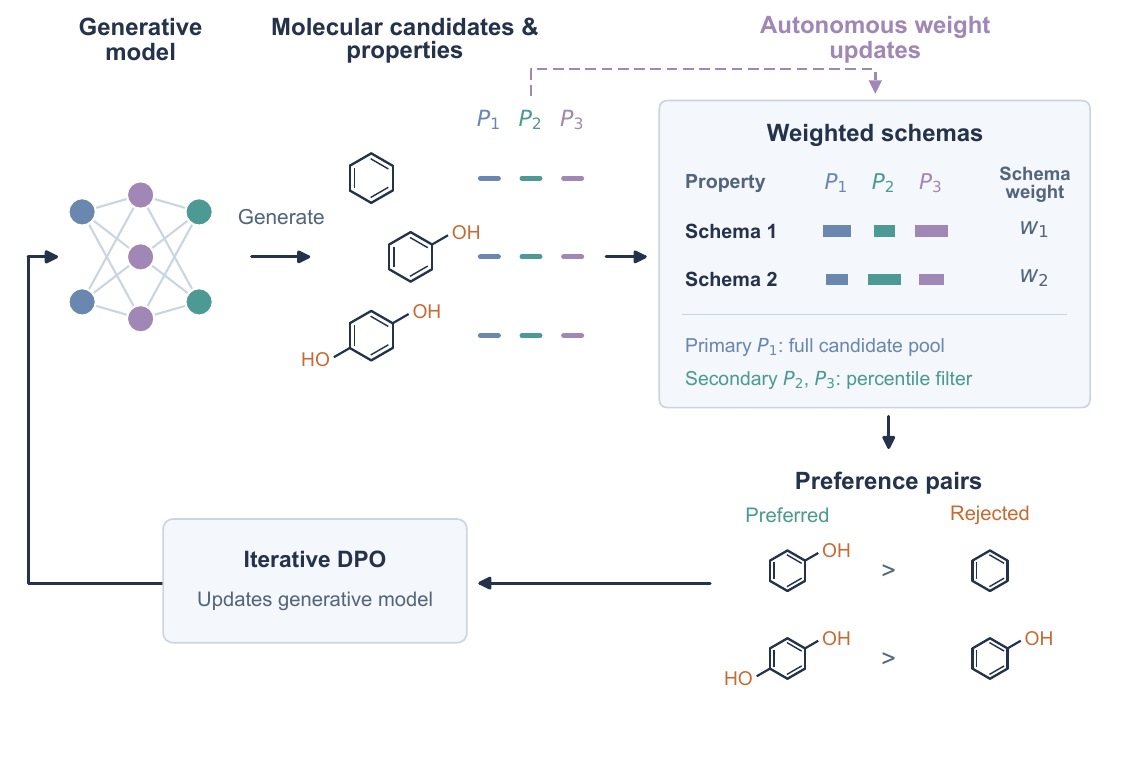}
\caption{\textbf{Iterative molecular design with weighted preferences.} A chemical language generative model proposes candidate molecules, whose properties $P_1$--$P_3$ are evaluated. Weighted schemas define how these evaluations become comparisons and what makes a molecule preferred for each property. Primary $P_1$ comparisons can draw on all valid candidates while a percentile threshold on $P_1$ selects candidates allowed for secondary $P_2$ and $P_3$ comparisons. Colored bars show the property weights controlling the proportions of $P_1$--$P_3$ comparisons within each schema, while in this schematics $w_1$ and $w_2$ are the schema meta-weights  controlling the proportions drawn from the two schemas. The preferred-rejected pairs at lower right illustrate a preference for greater heavy atom count. Direct preference optimization (DPO) uses the combined pairs to update the model which then generates new candidates, and the cycle repeats. Property weights and meta-weights may remain fixed or be updated autonomously using feedback on generated properties relative to specified targets (dashed purple path).}
\label{fig:framework}
\end{figure}

Direct preference optimization (DPO) offers an alternative in which pairs of preferred and rejected outputs provide the training signal.~\cite{rafailov2023direct,lambert2024tulu} By adjusting their relative likelihoods with respect to a reference policy, DPO allows preference-based objectives to be optimized without training a separate reward model. Molecular applications have demonstrated its use for incorporating chemical preferences,~\cite{park2023preference} generating ligands in the DPOBind study,~\cite{bastodpobind} and integrating property alignment with molecular search.~\cite{ji2025toward} SmileyLlama uses supervised fine-tuning and DPO to direct a language model towards requested molecular properties,~\cite{cavanagh2026smileyllama} while curriculum-based molecular DPO shows that the organization of preference data can influence the optimization process.~\cite{hou2025novo} Iterative DPO further renews the preference data and reference policy as training proceeds.~\cite{tu2025enhancingllmreasoningiterative,liu2024iterative,pang2024iterative} Together, these developments establish preference learning as a means of adapting molecular generators and motivate closer attention to how the preference dataset represents multiple design objectives.

The composition of preference data offers a way to express competing molecular requirements. Comparisons can be constructed separately for different properties and combined in controlled proportions, retaining the identity of each objective in the training data. Multidimensional preference mixing and performance-driven weight updates have been explored in language-model alignment,~\cite{sun2025listwise} while adaptive objectives in reinforcement learning~\cite{kirsch2019improving,xu2020meta} and target-aware weight scheduling for molecular reward optimization~\cite{leuschner2026scalarization} provide related approaches. The balance between molecular objectives depends on more than their weights: it also depends on which candidates are selected for comparison. 

Here, we use weighted preference schemas to control both the molecular comparisons associated with each objective and their contribution to iterative direct preference optimization. Secondary comparisons are drawn from candidates that perform relatively well on a primary property, while the schema weights determine how the resulting preferences are combined. We first examine how fixed weights and iterative renewal of the preference data shape generation, then allow the weights to respond autonomously to specified property targets. Across drug-like molecules, carbon dioxide-binding compounds, and energetic materials, these choices steer generated property distributions. In the carbon dioxide-binding and energetic material studies, broader schemas also moderate the decline in molecular uniqueness seen with more restrictive preferences.

\section{Results}
\label{sec:results}

The weighted-preference framework translates molecular design requirements into comparisons used to train a chemical language model (Fig.~\ref{fig:framework}). At the center of this approach is a schema that specifies the properties of interest, what constitutes a favorable change in each property, and the relative contributions of their comparisons to training. The model first generates candidate molecules, whose properties are evaluated using molecular descriptors, learned surrogates, or atomistic simulations. These evaluations provide the basis for constructing a separate set of preferred-rejected molecular pairs for each property. Primary property comparisons are constructed from the full set of valid candidates, while secondary comparisons are restricted to molecules that meet a percentile threshold $(p)$ in the primary-property ranking. Setting $(p=0.5)$ retains the half of the generated population with the most favorable values of the primary property for secondary comparisons, whereas $(p=0)$ allows all valid candidates to be used. For example, choosing the quantitative estimate of druglikeness (QED) as the primary property allows synthetic accessibility (SA) and molecular size to be introduced as secondary objectives among candidates with relatively high QED. 

To control the balance between competing objectives, we combine the pairs constructed for each property into a single training dataset. Each property is assigned a weight that determines its share of the pairs in this dataset. In the drug-like example, QED:SA:molecular size weights of 1:1:2 produce a dataset containing one quarter of its pairs selected according to QED, one quarter according to SA, and one half according to molecular size. The number of pairs available for each property limits the total dataset size, which is chosen to preserve the requested proportions as closely as integer pair counts allow (Methods). The same approach allows several weighted schemas to contribute to a single training dataset. Each schema defines its own properties, preferences, and balance of property comparisons, while an additional meta-weight determines its contribution relative to the other schemas. When several schemas are combined, the weight $w_{i,j}$ assigned to schema $j$ at iteration $i$ determines the approximate number of pairs it contributes to the training dataset, $n_{i,j} \simeq N_i w_{i,j}/\sum_k w_{i,k}$, where $N_i$ is the total number of preferred-rejected pairs at that iteration and the sum runs over the schemas being combined. The same relation applies to the property weights within a single schema. Weighting can therefore control both the balance between properties within a schema and the balance between schemas in the combined dataset.

As the model learns, the population of molecules it generates changes, allowing us to construct new preference pairs at each iteration. Each cycle, termed a meta-epoch, renews the training dataset and the reference model that provides a fixed baseline during preference training. At either level, the weights can remain fixed at their initial values $w_{0,j}$ or be adjusted autonomously using feedback from the generated molecules. For autonomous weighting, this feedback describes both how far a property remains from its target and how it changed during the preceding cycle. We consider 
\begin{equation}
w_{i,j}=\begin{cases}
w_{0,j}, & \text{fixed weighting}, \\
w_{i-1,j}+\operatorname{sgn}(d_{ij})\left(\alpha\Delta_{ij}+\beta d_{ij}\right), & \text{autonomous weighting},
\end{cases}
\label{eq:weight_update}
\end{equation}
as the weight-update rule. Here, $j$ identifies the property or schema whose weight or meta-weight is being updated. The distance $d_{ij}$ and the training-momentum $\Delta_{ij}$ compare the most recently observed value of metric $j$ with its target and with the value from the preceding cycle, respectively (Methods). Both quantities are evaluated after each cycle to update the selected weights for the next iteration. The hyperparameters  $\alpha$ and $\beta$ control the contributions of training momentum and target distance. Property values are normalized before calculating the feedback to account for differences in units and scales.

The combined preference dataset is used to train the chemical language model through DPO.~\cite{rafailov2023direct} At the beginning of each meta-epoch, a copy of the generative model is retained as the reference and held fixed throughout that training cycle.  For a preferred molecule and its rejected counterpart, represented by chemical token sequences $y_c$ and $y_r$, respectively, we minimize the following loss function:
\begin{equation}
\ell_\theta(y_c,y_r)=-\log\sigma\!\left(\gamma\left[r_\theta(y_c)-r_\theta(y_r)\right]\right).
\label{eq:results_preference_loss}
\end{equation}
Here, $r_\theta(y)$ measures how the probability assigned to the chemical token sequence $y$ by the trainable model differs from that assigned by the reference model. The sigmoid function $\sigma$ converts the scaled difference between the $r_\theta(y_c)$ and $r_\theta(y_r)$ into a preference probability, with $\gamma$ controlling the scale. Minimizing this loss across the combined dataset encourages the model to favor preferred molecules over their rejected counterparts relative to the reference model (Methods).

We implement the framework using $\chi$hem-GPT-2, a transformer-based chemical language model developed from our earlier $\chi$hem-GPT architecture.~\cite{salij2026generative} The model is pretrained on eight million molecules from SAFE~\cite{noutahi2024gotta} and learns to generate molecules represented as GroupSELFIES token sequences.~\cite{cheng2023group} We consider drug-like molecules, $\mathrm{CO_2}$-binding compounds, and energetic materials. These applications require different properties and evaluation methods, allowing us to examine whether the same preference construction can accommodate distinct molecular design problems. Supervised fine-tuning prepares the model for each application using drug-like molecules with $\mathrm{QED}\geq0.7$, $\mathrm{CO_2}$-bound amine-containing molecules,~\cite{davis2024design} or the AL-38K energetic material dataset,~\cite{ullberg2026active} respectively. For drug-like molecules, QED, SA score, and heavy atom count are calculated directly from molecular structures. For $\mathrm{CO_2}$ binding, an in-house trained Chemprop model~\cite{heid2023chemprop} predicts the binding enthalpies used to construct preferences. The energetic material studies likewise use Chemprop models we developed to predict detonation properties and minimum bond dissociation enthalpy, a proxy for thermal stability  (Methods). Within each experiment, the compared training strategies share the same baseline model. The drug-like study includes both static preference datasets, constructed once before training, and iterative datasets renewed at each iteration. The target-directed drug-like and energetic material comparisons further examine whether autonomous weight updates change the response obtained with fixed schema weights. Table~\ref{tab:summary} in Methods summarizes the comparisons across the three applications and points to the figures in which their results are shown.

\subsection{Balancing druglikeness, synthesizability, and molecular size}
\label{sec:druglike_results}

We first explore whether comparable improvements in druglikeness and synthetic accessibility can be obtained while retaining different molecular sizes. This question arises because QED already includes molecular weight among its eight descriptor contributions,~\cite{bickerton2012quantifying} while the SA score includes fragment contributions and molecular-complexity terms, including a size penalty.~\cite{ertl2009estimation} Favoring higher QED or lower SA score (i.e., greater synthesizability) can therefore also change molecular size, though this property is generally not listed as an optimization objective in regular inverse design approaches. Starting from the same drug-like model, we compare training that favors only higher QED (iterative DPO, IDPO) with training that also includes preferences for lower SA score and greater heavy atom counts (iterative weighted-schema DPO, IWSDPO). For IWSDPO, the QED:SA:size weights are 1:1:2, with SA and size pairs constructed from the better-performing half of the QED ranking $(p=0.5)$. Both methods generate $8,192$ candidates per meta-epoch and renew their preference data and reference model over four meta-epochs. Comparing IDPO with IWSDPO hence shows how adding feasibility and size preferences changes the molecules produced by the same iterative training procedure. To examine whether these weighted preferences remain effective without renewing their molecular examples, we also include two weighted-schema DPO (WSDPO) controls. They use the same weights and percentile threshold as IWSDPO, but train on a preference dataset constructed only once. 

\begin{figure}[!t]
\centering
\includegraphics[width=\linewidth]{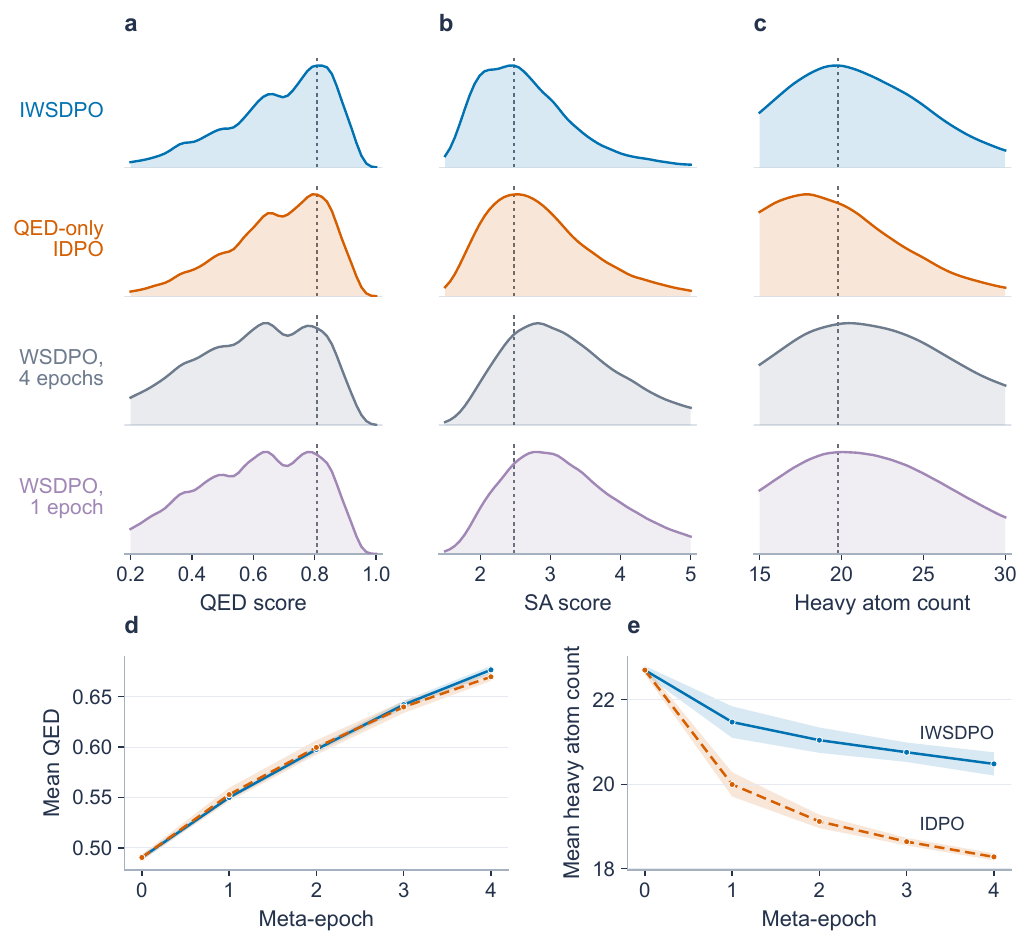}
\caption{\textbf{Fixed weighted preferences and iterative renewal in drug-like molecular generation}. Final distributions of the (a) quantitative estimate of druglikeness, (b) synthetic accessibility score, and (c) heavy atom count. From top to bottom, the rows show iterative weighted-schema direct preference optimization (DPO), QED-only iterative DPO, and weighted-schema DPO trained for four or one epoch on preference pairs constructed once, respectively. IWSDPO and both WSDPO schemas favor higher QED, lower SA score, and greater heavy atom count with QED:SA:size weights of 1:1:2. QED pairs draw from all valid candidates; SA and size pairs draw from the half with more favorable QED. Each distribution is scaled independently to unit peak, and the dashed vertical line in each column marks the corresponding IWSDPO peak. (d) Mean QED and  (e) heavy atom count during four meta-epochs of IWSDPO (blue) and IDPO (orange); meta-epoch 0 shows their common starting model. Both iterative methods generate $8,192$ candidates per meta-epoch. The four-epoch WSDPO control constructs its fixed pair dataset from $8,192$ initial generations, whereas the one-epoch control uses $32,768$. Shaded bands in (d,e) represent standard deviations from five independent runs.}
\label{fig:druglike_fixed}
\end{figure}

Figure~\ref{fig:druglike_fixed}a-c shows the final distributions of QED, SA score, and heavy atom count, respectively, with each row corresponding to one of the four training methods introduced above. The dashed vertical lines mark the IWSDPO peak for each property, providing a common reference for comparing the distributions. IWSDPO and QED-only IDPO produce similar QED distributions, both peaking near $0.8$ (Fig. \ref{fig:druglike_fixed}a). Their SA distributions also reach their maxima at similar values, but IWSDPO has a slightly broader, flatter maximum extending toward lower SA scores, whereas IDPO has a more rounded peak and extends further toward unfavorable, higher SA values (Fig. \ref{fig:druglike_fixed}b). These differences show that the additional accessibility preferences influence how molecules are distributed around the SA maximum, even when its position changes slightly. Considering the full distribution therefore reveals a more favorable synthetic accessibility response under IWSDPO, alongside the comparable druglikeness improvement observed for both methods.

The effect of the weighted preferences is more pronounced in the molecular-size distribution (Fig. \ref{fig:druglike_fixed}c). IWSDPO shifts the molecular-size distribution toward greater heavy atom counts compared with QED-only IDPO. This is consistent with the intended size preference, showing that the weighted schema favors larger molecules while achieving a similar druglikeness response. Rather than allowing molecular size to change solely through its relationship with QED and SA, the weighted schema introduces comparisons that explicitly favor larger candidates among molecules with relatively favorable QED. The resulting size distribution therefore demonstrates control over a structural characteristic that is not preserved by QED-only training. Together, the distributions in Fig. \ref{fig:druglike_fixed}a-c show that similar QED distributions can accompany different accessibility and size profiles, allowing additional design requirements to influence which molecules become prevalent during training.

In relation to the control models, we note that both WSDPO approaches produce broader QED profiles extending toward lower values, while their SA peaks lie at higher, less favorable scores than those of the iterative methods. The WSDPO models also retain molecular-size distributions peaking near 20 heavy atoms, indicating that size retention is already achieved with static weighted preferences constructed before training. The benefit of IWSDPO is therefore the combination of this size retention with the more favorable QED and SA profiles obtained through iterative renewal. The two controls reach broadly similar outcomes despite their different allocations: one uses 8,192 initial generations and four training epochs, while the other uses 32,768 initial generations and one training epoch. Neither increasing the initial candidate pool nor repeatedly training on a smaller fixed dataset reproduces the response obtained through iterative renewal. Renewing the molecular examples allows the comparisons to follow the changing property ranges sampled by the model, consistent with iterative DPO studies that update the preference data and reference model together~\cite{pang2024iterative} and molecular DPO approaches that adjust the composition and difficulty of training pairs.~\cite{hou2025novo}

Fig. \ref{fig:druglike_fixed}d-e show how the differences between IDPO and IWSDPO develop over successive meta-epochs. The mean-QED curves nearly overlap, increasing from approximately $0.49$ to $0.67$ over four meta-epochs. The mean-size curves, however, separate from the first meta-epoch: starting from about 23 heavy atoms, IDPO falls to approximately $18.3$, while IWSDPO retains a mean near $20.5$. The greater molecular size observed in the final IWSDPO distribution thus reflects a sustained difference during training. Overall, although both iterative methods reduce mean size during training, the iterative weighted schema limits this reduction while improving QED and SA scores. Here, retaining larger molecules is a specified design requirement, and the comparison shows that this requirement can be incorporated without substantially compromising the observed druglikeness improvement.

The comparisons above use a primary-property percentile threshold of $p=0.5$ to construct SA and heavy atom count pairs from the better-performing half of the QED ranking. To examine how this selection affects the generated molecules, we vary $p$ while keeping the QED:SA:size weights fixed at 1:1:2 as shown in Fig. \ref{fig:si_pharma_percentiles}. When the restriction is removed at $p=0$, allowing all valid molecules to contribute secondary pairs, the final QED distribution develops a distinct low-QED peak, while the heavy atom distribution develops an additional peak corresponding to very small molecules. Secondary comparisons from unrestricted primary preferences therefore produce a less favorable druglikeness response despite retaining the same property preferences and weights. For thresholds between $p=0.3$ and $p=0.7$, the QED, SA, and heavy atom distributions remain broadly similar, with modest changes in their shapes and peak positions. The clearest effect of applying the filter is thus the suppression of the low-QED and very-small-molecule peaks. Without filtering, a molecule can be preferred for its synthesizability or size even if its druglikeness is poor. Applying the threshold instead confines these comparisons to candidates with relatively favorable QED, maintaining the connection between the secondary requirements and the primary objective. The weights determine the proportions of comparisons, whereas the percentile threshold determines which molecules supply them. Increasing $p$ also reduces the number of candidates available for secondary pairs, so the comparison reflects changes in both the molecular examples and the number of available comparisons. These results support filtering before the secondary comparisons but do not establish a clear advantage for $p=0.5$ over the other nonzero thresholds examined.

\subsection{Optimizing materials for carbon dioxide capture}
\label{sec:co2_results}

We next consider carbon dioxide capture by amine-functionalized materials, focusing on the molecular sites where binding occurs.~\cite{davis2024design} A molecule may contain several amine groups, and the binding enthalpy will depend on which group reacts with carbon dioxide. We refer to the unbound molecule as the parent and to each structure formed after carbon dioxide binding as a child. The $\chi$hem-GPT-2 model, fine-tuned here for this application, generates the child structures, so each candidate represents a particular binding configuration. A Chemprop surrogate model then predicts the corresponding binding enthalpy, which supplies the primary preference: within each pair, the structure with lower predicted binding enthalpy is preferred, i.e., the model learns to favor sites with stronger predicted binding. Starting from the same fine-tuned model, we compare training that favors binding enthalpy alone with three weighted schemas that introduce synthesizability and molecular-size requirements. The first combines preferences for lower binding enthalpy and lower SA score with equal weights. The other two additionally favor greater heavy atom count, using enthalpy:SA:size weights of 1:2:1 for schema A and 1:1:4 for schema B. Schema A therefore gives greater emphasis to synthesizability, whereas schema B assigns a larger share of the comparisons to molecular size. In all three weighted schemas, secondary comparisons are constructed from the half of valid candidates with the strongest predicted binding enthalpies $(p=0.5)$, keeping these additional requirements focused on molecules with relatively favorable binding. The weights remain fixed throughout four meta-epochs, while the molecular examples and reference model are renewed at each iteration.
\begin{figure}[!b]
\centering
\includegraphics[width=\linewidth]{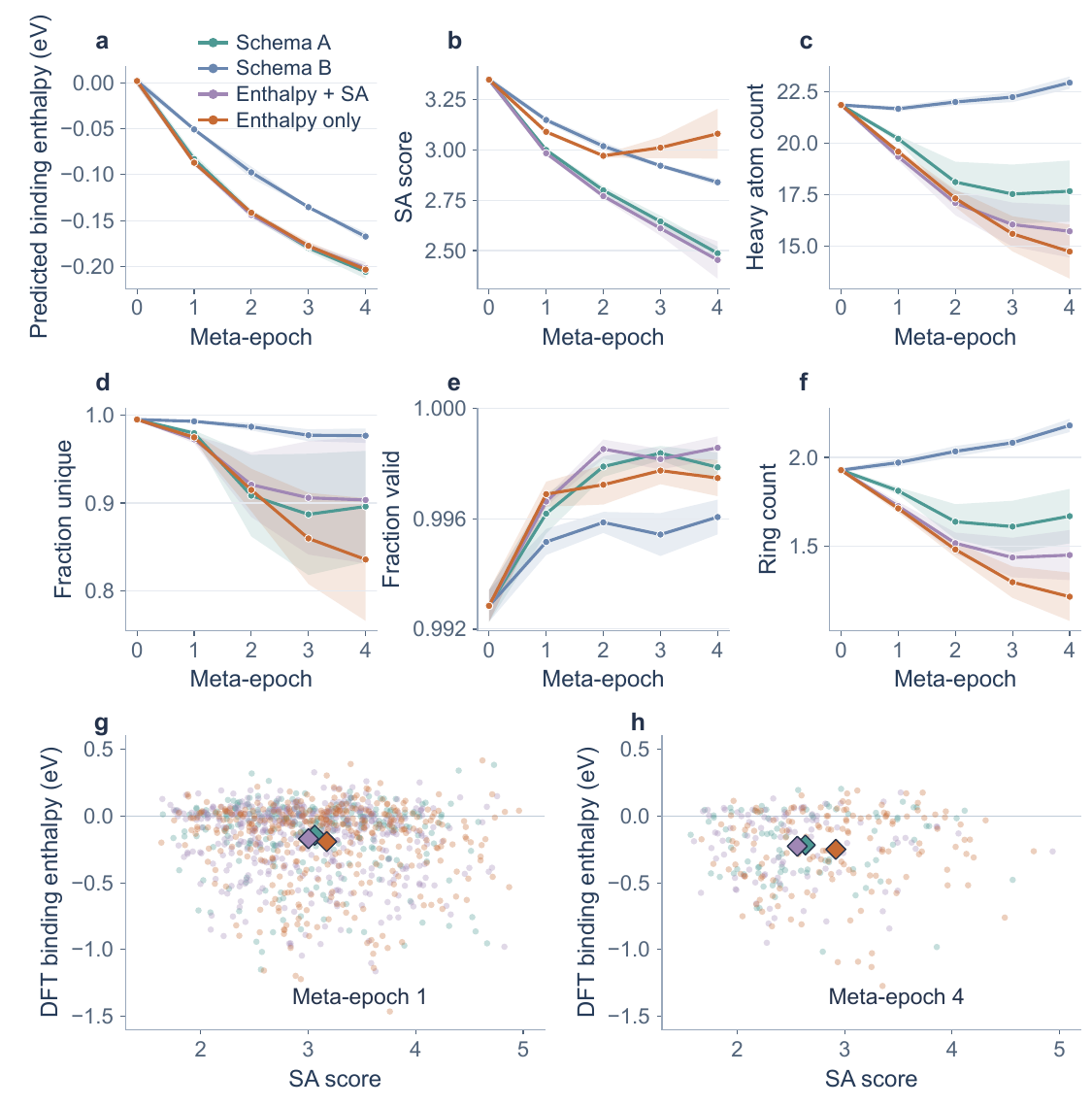}
\caption{\textbf{Iterative direct preference optimization for CO$_2$ binding at amine-functionalized materials}. Mean (a) Chemprop-predicted binding enthalpy, (b) synthetic accessibility score, (c) heavy atom count, (d) fraction unique, (e) fraction valid, and (f) ring count during four meta-epochs. The trajectories compare enthalpy-only training, enthalpy + SA with weights 1:1, Schema A with enthalpy:SA:size weights 1:2:1, and Schema B with weights 1:1:4. Primary comparisons favor lower (i.e., stronger) predicted binding enthalpy; secondary comparisons favor lower SA score or greater heavy atom count among the half of valid candidates with more favorable predicted enthalpy. Meta-epoch 0 shows the common supervised model for all cases. Shaded bands in the trajectory panels represent standard deviations from five independent runs. Density functional theory binding enthalpy against SA score for selected bound structures after (g) meta-epoch 1 and (h) meta-epoch 4. Points represent individual evaluated structures, and diamonds mark the means for enthalpy-only training, enthalpy + SA, and Schema A.}
\label{fig:co2}
\end{figure}

Figures~\ref{fig:co2}a-c show how the mean surrogate-predicted binding enthalpy, SA score, and heavy atom count change during training. The enthalpy-only model, the enthalpy + SA model, and schema A follow nearly overlapping enthalpy trajectories, decreasing binding enthalpy from approximately zero to $-0.20\ \mathrm{eV}$ (Fig. \ref{fig:co2}a). Their SA trajectories, however, diverge. Under enthalpy-only training, the mean SA score initially falls from about 3.35 to 3.0 but then rises over the remaining meta-epochs. The early improvement in synthesizability that accompanies stronger predicted binding is therefore not sustained when SA is absent from the preference comparisons. When SA is included as a secondary objective, its mean score continues to fall throughout training, reaching approximately 2.5 for both the enthalpy + SA model and schema A (Fig. \ref{fig:co2}b). The molecular-size trajectories reveal a further distinction: enthalpy-only training reduces the mean heavy atom count from about 22 to 15, while adding SA comparisons retains a mean near 16. Schema A instead finishes near 18 heavy atoms while reaching similar mean binding enthalpy and SA score to the enthalpy + SA model (Fig. \ref{fig:co2}c). As in the drug-like example, the additional size comparisons moderate the decrease in molecular size without substantially changing the observed improvements in the other two properties.

Increasing the relative emphasis on size produces a different compromise under schema B. Its mean heavy atom count remains near 22-23 throughout the four meta-epochs (Fig. \ref{fig:co2}c), but its final predicted binding enthalpy is slightly less favorable, at approximately $-0.17,\mathrm{eV}$, and its SA score is higher, near $2.8$ (Fig. \ref{fig:co2}a,b). Compared with schema A, retaining more of the starting molecular size is therefore accompanied by smaller improvements in predicted binding and synthesizability. The change from A to B alters the proportions of both SA and size comparisons, so this result reflects a different balance between the requirements rather than the effect of size comparisons alone. The population statistics show another consequence of that balance. Figure~\ref{fig:co2}d reports molecular uniqueness, i.e., the fraction of valid outputs representing distinct motifs. All four models begin near unity, but their trajectories separate during training. Schema B finishes near $0.98$, compared with approximately $0.84$ for enthalpy-only training and $0.90$ for both schema A and enthalpy + SA. For the same generation budget, schema B thus supplies more distinct candidates while retaining larger molecules, although schema A does not show the same uniqueness advantage over the enthalpy + SA method. Validity of generated molecules remains high across all four methods, rising from approximately $0.992$ to $0.996$-$0.999$ (Fig. \ref{fig:co2}e). Figure~\ref{fig:co2}f provides further structural context for these differences. Mean ring count falls from about $1.9$ to $1.2$ under enthalpy-only training, finishes near $1.7$ under schema A, and rises to approximately $2.2$ under schema B. Ring count is not a preference in these schemas, yet the methods that retain larger molecules also retain more rings on average. This association shows that changing the balance of binding, SA, and size comparisons affects structural characteristics beyond those directly selected for training. Together, panels d-f show that schema B’s modest tradeoff in predicted binding and synthesizability accompanies both greater size retention and a larger number of distinct generated candidates.

To examine whether the CO$_2$ binding response extends beyond the surrogate model predictions used for training, we evaluate generated child structures with density functional theory (DFT; see Methods). Figure~\ref{fig:co2}g,h shows the CO$_2$ binding enthalpies calculated via DFT against SA score after the first and fourth meta-epochs, respectively. Each point represents an evaluated molecule, while the diamonds mark the reported means for enthalpy-only training, enthalpy + SA, and schema A. Between these stages, mean DFT binding enthalpy decreases from approximately $-0.19$ to $-0.25\ \mathrm{eV}$ for enthalpy-only training, from $-0.17$ to $-0.23\ \mathrm{eV}$ for enthalpy + SA, and from $-0.14$ to $-0.22\ \mathrm{eV}$ for schema A. All three evaluated groups therefore shift toward more favorable binding, though one can notice that individual binding enthalpies overlap substantially, and the enthalpy-only group contains many of the strongest binders in the displayed set. The two schemas with explicit SA comparisons also move toward lower SA scores, whereas enthalpy-only training has the least favorable mean SA score at the final stage. Individual binding enthalpies overlap substantially, and the enthalpy-only group contains systems with the strongest CO$_2$ binding in the displayed set. The DFT results support the direction of the binding improvement among these molecules and show how that improvement accompanies different synthesizability responses.

\subsection{Molecular uniqueness in energetic material optimization}
\label{sec:energetic_results}
\begin{figure}[!t]
\centering
\includegraphics[width=1.0\linewidth]{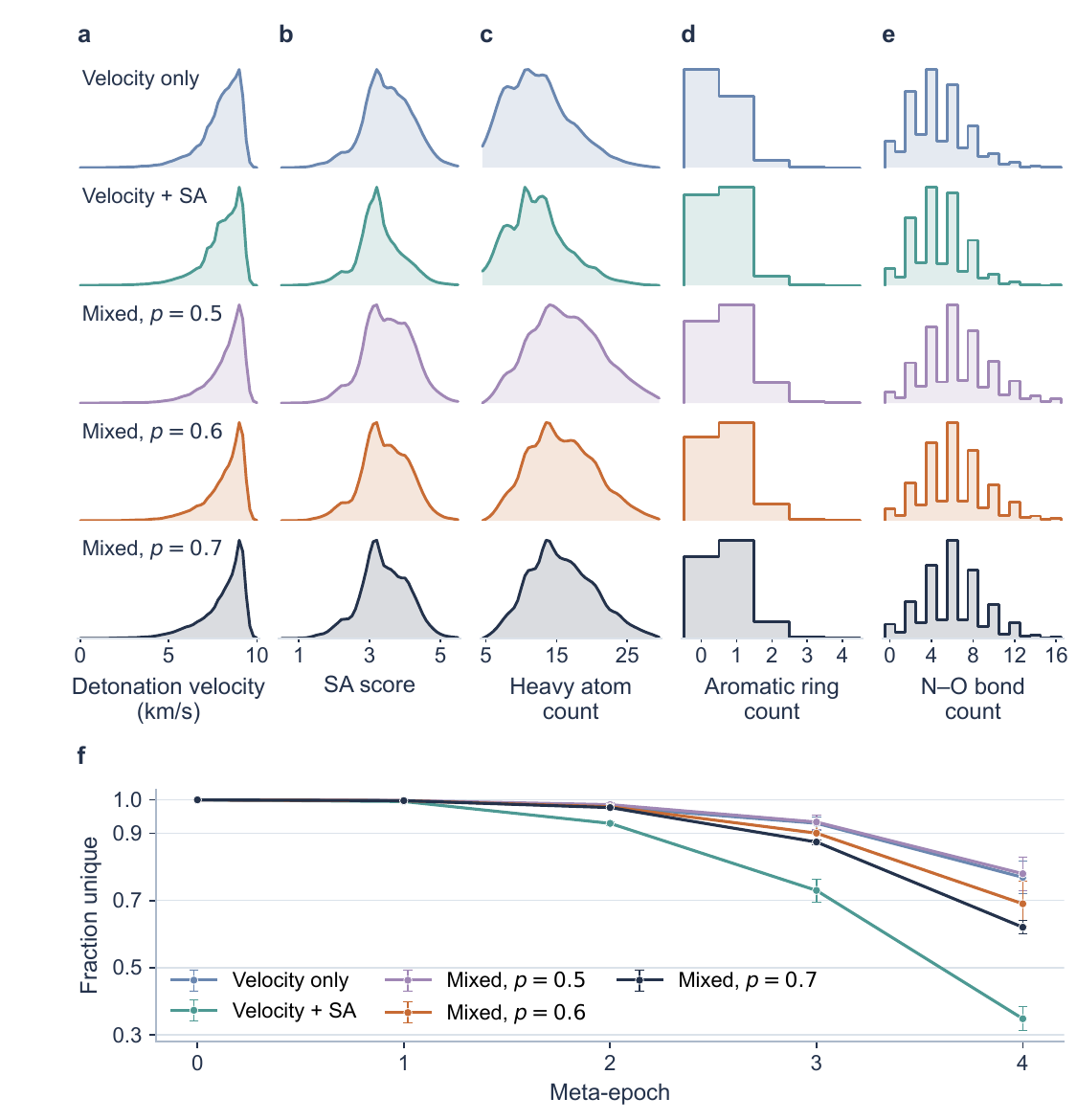}
\caption{\textbf{Fixed weighted direct preference optimization in energetic material generation}. Final distributions of (a) detonation velocity, (b) synthetic accessibility score, (c) heavy atom count, (d) aromatic ring count, and (e) N--O bond count. The rows show velocity-only training, velocity + SA with weights 1:1, and a mixed schema with primary property percentile threshold at $p=0.5$, $0.6$, and $0.7$. The mixed schema favors higher velocity, lower SA score, greater heavy atom count, and retention of ring bonds, with velocity:SA:size:ring closure weights of 1:1:2:0.5. The percentile threshold for the  velocity + SA schema uses $p=0.5$. Each distribution is scaled independently to unit peak. (f) The proportion of valid generated molecules with distinct identities over four meta-epochs. All five methods start from the same datasets, retain fixed weights, and renew preference pairs at each meta-epoch; meta-epoch 0 shows their common starting model. Error bars in (f) represent standard deviations from five independent runs.}
\label{fig:energetic_fixed}
\end{figure}

We next examine energetic materials, using higher predicted detonation velocity as the primary preference. To prepare a common starting model, we fine-tune the chemical language model on AL-38K and then carry out one DPO training round using XPref-31K, a preference-pair dataset constructed from AL-38K (Methods). All five iterative comparisons begin from this model. One schema constructs pairs favoring higher detonation velocity alone; a second adds pairs favoring lower SA score, with velocity:SA weights of 1:1. The other three comparisons use a mixed schema that adds separate pairs favoring greater heavy atom count and ring closure to the velocity and SA pairs. The velocity:SA:heavy atom count:ring closure weights are 1:1:2:0.5. The ring closure pairs favor an original ring-containing molecule over a counterpart in which a ring bond has been broken. Within the mixed schema, we vary the velocity percentile threshold used to select candidates for SA, size, and ring closure comparisons, setting $p=0.5$, $0.6$, or $0.7$. The velocity + SA schema uses $p=0.5$. All five comparisons renew their preference data and reference model over four meta-epochs while retaining their initial weights. These comparisons allow us to examine how synthesizability and structural preferences change the generated molecules alongside the pursuit of higher predicted detonation velocity.

Figures~\ref{fig:energetic_fixed}a-e compares the final distributions of predicted detonation velocity, SA score, heavy atom count, aromatic ring count, and N--O bond count, with each row representing one of the five training comparisons. In the recorded endpoint profiles, all five detonation velocity distributions peak near $9\,\mathrm{km/s}$, although the velocity-only distribution has a more pronounced shoulder toward lower detonation velocities (Fig. \ref{fig:energetic_fixed}a). The effect of adding SA comparisons is clearer in the SA distributions (Fig. \ref{fig:energetic_fixed}b). Their maxima remain near $3.2$, but the velocity + SA profile falls more sharply toward higher, less favorable scores than the velocity-only profile. The mixed schemas also include SA preferences, yet their high-SA sides remain broader, particularly at $p=0.5$. The heavy atom distributions show the accompanying structural difference (Fig. \ref{fig:energetic_fixed}c). Velocity-only and velocity + SA training favor smaller molecules, whereas the mixed schemas peak near 14 heavy atoms and retain more of the larger-molecule range. The recorded endpoints thus combine similar peak predicted detonation velocities with distinct synthesizability and size profiles. The larger molecules are consistent with the explicit heavy atom preference in the mixed schema, while velocity + SA produces the narrowest profile concentrated toward favorable SA scores. The remaining property panels show how aromatic-ring and N--O bond counts vary across the same generated populations (Figs. \ref{fig:energetic_fixed}d-e). Aromatic-ring count changes modestly: velocity-only training peaks at zero aromatic rings, whereas the other methods peak at one, and the mixed schemas have a somewhat larger contribution from molecules with two aromatic rings. The N--O bond-count distributions differ more clearly, peaking near four for velocity-only and velocity + SA training and near six for the mixed schemas, with more of the mixed-schema profiles at higher counts. Neither the shared XPref-31K preparation nor these iterative schemas uses N--O bond count to construct preference pairs. The mixed schemas nevertheless produce populations with higher N--O counts and greater molecular size than the velocity-only and velocity + SA comparisons (Fig. \ref{fig:energetic_fixed}c,e), while their predicted detonation velocity distributions continue to peak near $9\,\mathrm{km/s}$.

The property distributions in Figures~\ref{fig:energetic_fixed}a-e show which values occur frequently, but they do not indicate how many different molecules the model proposes. We therefore track uniqueness, the fraction of valid generated molecules with distinct identities, through the four meta-epochs (Fig. \ref{fig:energetic_fixed}f). The trajectories remain close through the first meta-epoch and then separate as the training populations get updated through the guidance of the weighted schemas. Velocity-only training finishes near 0.77, whereas velocity + SA falls to approximately 0.35. Thus, the more favorable SA profile obtained by adding an SA comparison alone is accompanied by many more repeated proposed structures. The mixed comparisons retain a substantially higher fraction of distinct molecules among valid outputs. For example, the mixed schema at $p=0.5$ retains uniqueness near 0.78 while also shifting its heavy atom distribution toward larger molecules (Fig.~\ref{fig:energetic_fixed}c). Within the mixed schema, raising $p$ from 0.5 to 0.6 and 0.7 restricts the SA, size, and ring closure pairs to candidates with progressively more favorable predicted velocity, yet final uniqueness decreases to approximately 0.69 and 0.62, respectively. For $p=0.7$, much of the decline occurs between meta-epochs 3 and 4, when uniqueness falls from about 0.87 to 0.62. Because the schema weights are unchanged, these runs show that the velocity threshold used to select candidates for secondary comparisons also influences how often the model repeats molecules.

AL-38K spans a broad range of molecular sizes, ring structures, and oxygen balances (Fig. \ref{fig:si_x38k}), rather than containing only molecules with the profiles favored during iterative training. Oxygen balance and aromatic-ring count both enter the common XPref-31K preparation, but neither receives a direct comparison in the subsequent mixed schema (see Methods).

\subsection{Autonomous weighting for target-directed molecular design}
\label{sec:autonomous_results}

The preceding comparisons use fixed weights to specify the balance of molecular preferences. Although the molecular examples change at each meta-epoch, the proportions assigned to the requirements remain constant. We now examine whether allowing that balance to respond to the generated properties changes the outcome of training. For this purpose, we compare fixed iterative weighted schemas (IWSDPO) with autonomous weighted schemas DPO (AWSDPO), which adjust the balance of preference pairs using the target-distance and training-momentum feedback introduced in Eq.~(\ref{eq:weight_update}). Both procedures renew the molecular examples and reference model; the additional change in AWSDPO is the adjustment of the preference weights. Within each application, these comparisons share an initial model preparation and generate 16,384 sequences per meta-epoch before validity filtering and removal of duplicates (Methods). We consider drug-like and energetic material examples with specified property targets, using the corresponding fixed-weight response as the reference for assessing the contribution of autonomous updates. These experiments extend the same preference construction framework while asking whether feedback can improve or redirect a balance initially chosen by the user.

\begin{figure}[!ht]
\centering
\includegraphics[width=\linewidth]{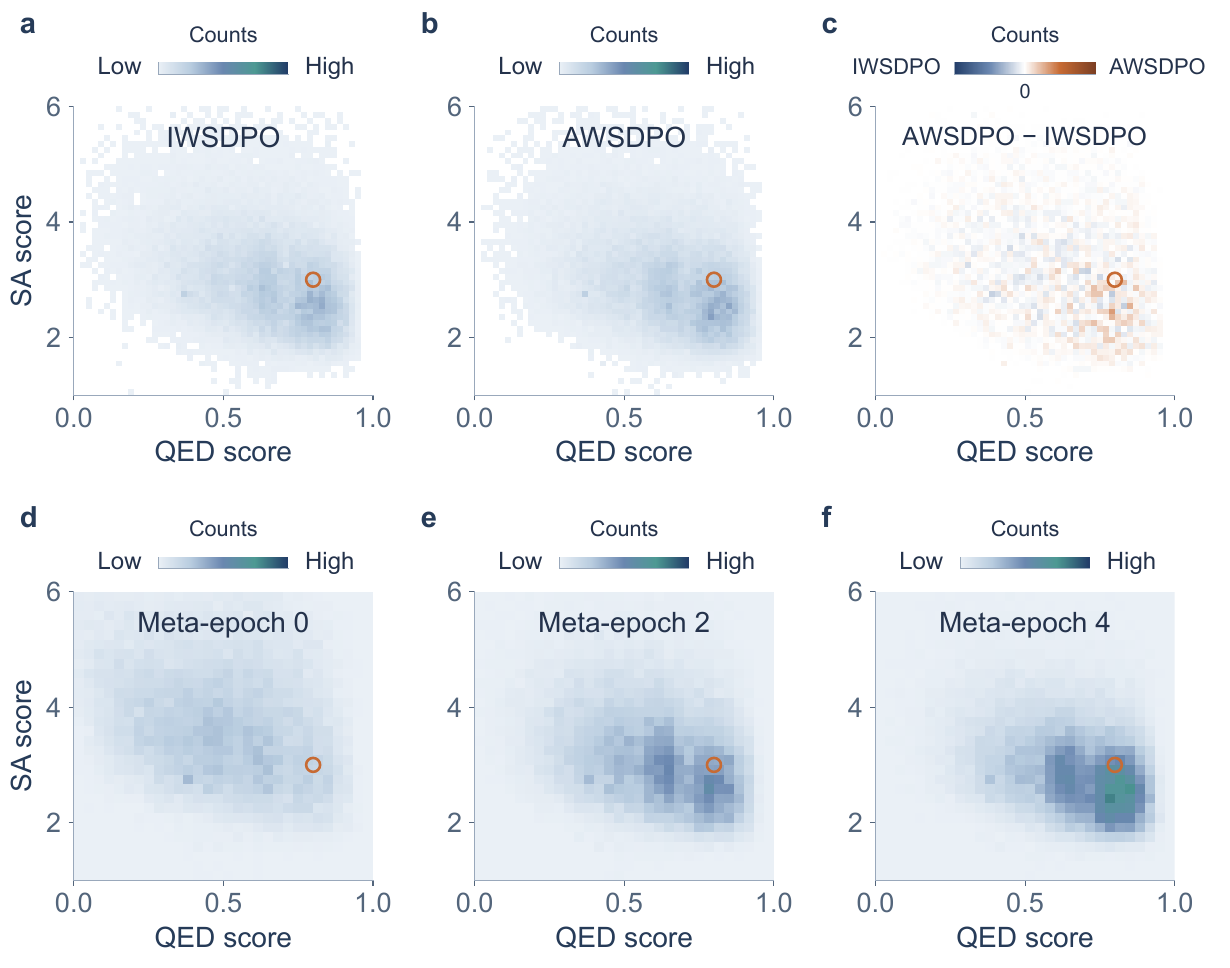}
\caption{\textbf{Autonomous weighted direct preference optimization in drug-like discovery}. Final joint distributions of the quantitative estimate of druglikeness and synthetic accessibility score for (a) iterative weighted-schema DPO and (b) autonomous weighted-schema DPO. (c) AWSDPO-minus-IWSDPO count, with blue indicating higher relative counts under IWSDPO and orange higher relative counts under AWSDPO. (d) Meta-epoch 0, (e) meta-epoch 2, and (f) meta-epoch 4 from a separately recorded AWSDPO example. Open circles mark the feedback targets, QED $ = 0.8$ and SA $ = 3$. Both methods use the same QED and SA preference comparisons, which also discourage departure from 20 heavy atoms (Methods). Their initial QED:SA property weights are 1:2. IWSDPO keeps this balance fixed, whereas AWSDPO updates it according to Eq.~(\ref{eq:weight_update}), with $(\alpha,\beta)=(-1,1)$.}
\label{fig:druglike_targets}
\end{figure}

For the drug-like example, one schema combines QED and SA comparisons with initial property weights of 1:2. The QED pairs target $\mathrm{QED}-0.001(N_H-20)^2=0.8$, while the SA pairs target $\mathrm{SA}-0.01(N_H-20)^2=3$, where $N_H$ is the number of heavy atoms (Methods). These formulas determine which molecule is preferred, while the relative weights between QED and SA scores determine how many QED and SA pairs enter the training data. The heavy atom terms above are motivated by the earlier drug-like results: QED-only training shifted the generated molecules toward smaller sizes, whereas the schema that included SA and size preferences moderated that shift (Fig.~\ref{fig:druglike_fixed}c,e). The reference of 20 heavy atoms is intended to limit similar drift while keeping only QED and SA for easier understanding of the model's behavior under autonomous weighted comparisons. IWSDPO keeps their relative weights fixed at 1:2 during all meta-epochs, whereas AWSDPO starts from the same values and updates these two weights within the schema after each meta-epoch (Eq.~\ref{eq:weight_update}). While the size terms $\propto (N_H-20)^2$ are used to choose preference pairs in both methods, they do not enter the relative weight update, which uses QED and $\mathrm{SA}$ with targets 0.8 and 3, respectively. The circles in Figure ~\ref{fig:druglike_targets} mark the corresponding  QED and SA targets at these values.

Figure~\ref{fig:druglike_targets}a,b shows the final joint distributions for IWSDPO and AWSDPO, respectively. The two methods generate molecules over similar ranges of QED and SA, with their greatest concentration at relatively high QED and SA scores a little below the marked target of 3. Lower SA scores indicate greater predicted synthesizability, and this below-target concentration appears under both fixed and autonomous weighting. The specified value guides preference construction and, for AWSDPO, feedback updates, but it does not require the generated molecules to be most frequent exactly at the target. The map in Fig. \ref{fig:druglike_targets}c shows the difference between autonomous and fixed methods: orange marks regions with higher relative counts under AWSDPO, whereas blue marks regions with higher relative counts under IWSDPO. The autonomous approach has a modestly greater concentration at high QED, particularly for SA scores between approximately 2 and 3, while the fixed schema is relatively more represented at somewhat lower QED. The example AWSDPO trajectory in Fig. \ref{fig:druglike_targets}d--f shows that the higher-QED, lower-SA region was already sampled by the starting model and becomes more concentrated over successive meta-epochs. The model's response to autonomous weighting in this drug-like example is consistent with the target-aware molecular optimization study of Leuschner et al., where the benefit of changing reward weights depended on the target's location within the starting property distribution and on how the properties were combined into a reward.~\cite{leuschner2026scalarization} Their procedure adjusts a composite reward, whereas our comparison changes the numbers of QED and SA pairs within one schema. In both cases, the response to adaptation needs to be considered alongside what the initial model and fixed priorities already provided. In the separate parameter comparison in Fig. \ref{fig:si_adaptive_parameters}, changing the contributions of training momentum and target distance modestly changes where molecules concentrate within a broadly similar QED--SA region. In this drug-like example, autonomous weighting increases the frequency of higher-QED molecules within a QED--SA region that the fixed-weight method already reaches.
\begin{figure}[!t]
\centering
\includegraphics[width=\linewidth]{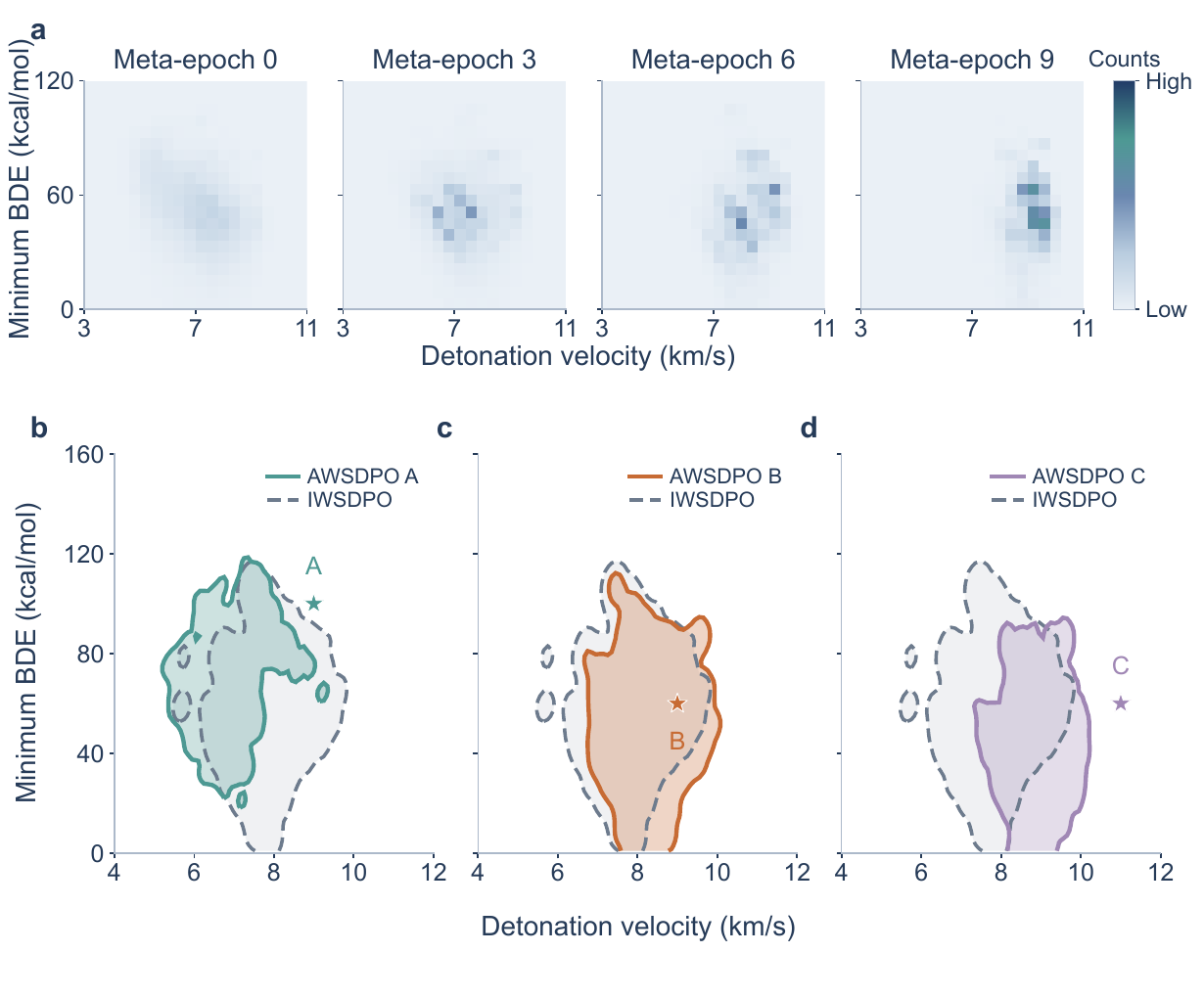}
\caption{\textbf{Autonomous weighting of performance and stability schemas in energetic material design}. (a) Generated-property heatmaps from an autonomous weighted-schema DPO (AWSDPO) run at meta-epochs 0, 3, 6, and 9. (b) Final joint distribution for AWSDPO target A, (c) for target B, and (d) for target C. Each of these three panels also shows the same fixed iterative weighted-schema DPO (IWSDPO) reference. Shaded areas highlight contours at a common estimated-density level, with solid colored outlines for AWSDPO and a dashed gray outline for IWSDPO. Stars mark the target pairs of detonation velocity (km/s) and minimum bond dissociation enthalpy (BDE; kcal/mol): A = $(9,100)$, B = $(9,60)$, and C = $(11,60)$. The performance schema favors higher predicted detonation velocity and aromatic ring count with property weights 1:1. The stability schema favors higher predicted minimum bond dissociation enthalpy (BDE), aromatic ring count, and N--O bond count with property weights 1:1:1. Both use $p=0.5$ to select candidates for secondary comparisons and begin with performance:stability meta-weights of 1.5:1. IWSDPO keeps this between-schema balance fixed, whereas AWSDPO updates it according to the selected target pair.}
\label{fig:energetic_targets}
\end{figure}

In the energetic material example, we explore how autonomous weighting changes the balance between two complete schemas focusing on performance and stability rather than between properties within one schema. The performance schema is designed to favor higher predicted detonation velocity and greater aromatic-ring count. The stability schema is designed to favor higher predicted minimum bond dissociation enthalpy (BDE), greater aromatic-ring count, and more N--O bonds. Both predicted properties are evaluated with learned surrogate models (Methods). In each schema, the structural comparisons are constructed from the half of the candidates with the most favorable value of its primary property ($p=0.5$). The initial performance:stability meta-weights are 1.5:1 for all cases, specifying the relative numbers of pairs supplied by the two schemas. IWSDPO keeps this balance fixed. We run AWSDPO with three different targets for detonation performance and minimum BDE, labeled A, B, and C. The desired (detonation velocity in km/s, minimum BDE in kcal/mol) values are A = $(9,100)$, B = $(9,60)$, and C = $(11,60)$ (Fig.~\ref{fig:energetic_targets}b--d). After each meta-epoch, AWSDPO compares the generated detonation performance and BDE with the chosen target and with their values from the preceding cycle, then updates the relative contributions of the two schemas. The target therefore influences how many pairs each schema contributes to the next training dataset. The rules for choosing preferred molecules and the property weights within each schema remain fixed (Methods).

Figure~\ref{fig:energetic_targets}a shows how the molecules generated by one AWSDPO run using target C change over meta-epochs 0, 3, 6, and 9. Each heatmap places the generated molecules according to their predicted performance and stability, with darker cells indicating property combinations that occur more frequently. The initial molecules span a broad region of this property plane. Over successive meta-epochs, the more populated region moves toward higher detonation velocity and becomes more concentrated.  Figures~\ref{fig:energetic_targets}b--d compare the final joint distributions for AWSDPO targets A, B, and C, respectively, with the fixed-weight IWSDPO result repeated in gray. The contours use the same estimated-density level in every panel, and the fills make their positions and overlap easier to compare. Relative to IWSDPO, the target A contour extends toward higher minimum BDE (panel b), whereas the target B and C contours reach farther toward higher detonation velocity (panels c,d), with C extending farthest. The higher-velocity reach of C is accompanied by lower minimum BDE than the highest-BDE region under A. These differences show how the feedback target changes the balance of predicted performance and stability among the generated molecules. 
\begin{figure}[!t]
\centering
\includegraphics[width=0.9\linewidth]{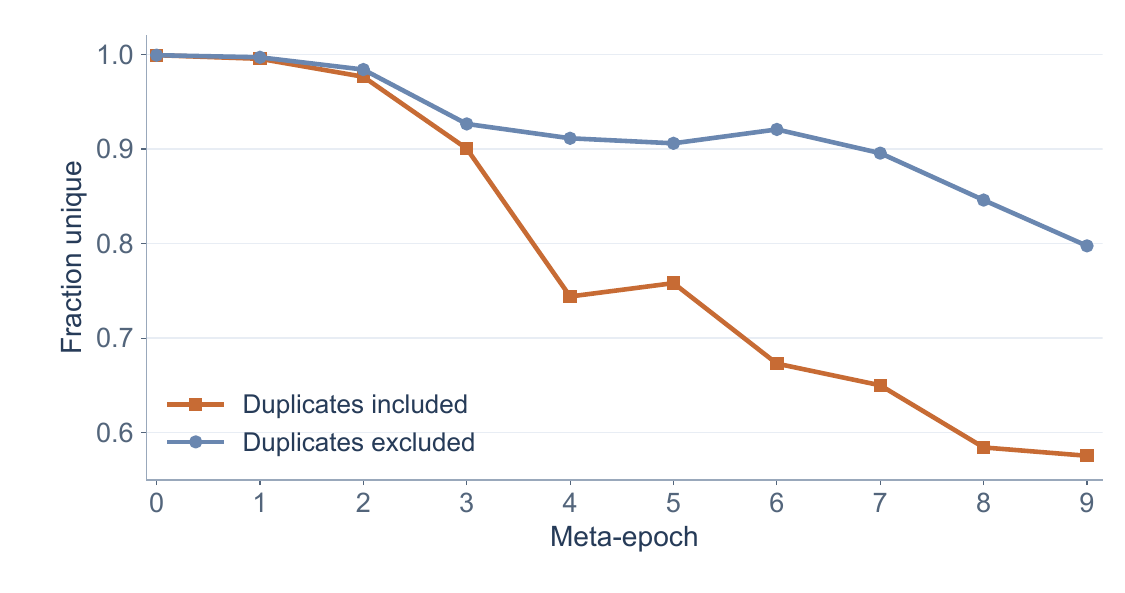}
\caption{\textbf{Effect of duplicate removal on iterative energetic material generation}. Fraction unique from meta-epoch 0 to 9 for two target-directed training runs. Orange squares show the run in which repeated canonical molecular structures remain in the candidate pool used to construct preference pairs; blue circles show the run in which they are removed before pairing. Fraction unique is the proportion of newly generated valid molecules with distinct identities, measured before the next candidate pool is deduplicated.}
\label{fig:adaptive_duplicates}
\end{figure}

The separation between the energetic material density contours is more pronounced than the difference between fixed and autonomous weighting in the drug-like example. In that earlier comparison, feedback changes the proportions of QED and SA pairs within one schema, while here it changes the contributions of two schemas with different sets of molecular comparisons. Increasing the contribution of the stability schema, for example, also increases the share of comparisons that favor more N--O bonds, a preference absent from the performance schema. Hence, the observed shifts reflect a change in the mixture of chemical preferences supplied to training, even though the direction favored by each individual comparison remains the same. Together, the two applications show that AWSDPO can refine a property distribution already reached with fixed weights or redirect the range of properties explored when the schemas represent distinct requirements.

Single-score controls for both applications are defined in Supplementary Section~\ref{sec:si_adaptive_controls} and compared with the weighted schemas in Supplementary Section~\ref{sec:si_autonomous_results} (Figs.~\ref{fig:si_adaptive_methods} and~\ref{fig:si_energetic_composite}).

The candidate pool also shapes the preference dataset since the model can generate several copies of the same molecule. In the target-directed studies, we remove repeated canonical molecular structures before constructing pairs, so that each distinct identity enters the candidate pool once. Figure~\ref{fig:adaptive_duplicates} examines the effect of this choice in two otherwise equivalent energetic material runs, one with repeated candidates removed and the other with them retained. Both begin with uniqueness close to one, but the generated populations become increasingly different over training. By the final displayed iteration, the run that removes duplicates retains uniqueness near $0.80$, whereas the run that retains them reaches approximately $0.58$. Uniqueness is measured on newly generated molecules before duplicates are removed, so this difference describes the model's subsequent proposals rather than a change in how the candidate pool was counted. Removing repeated candidates alters which molecular examples are available for preference construction and, in this comparison, reduces how often the trained model proposes the same molecule again. This result adds a second consideration to the balance set by the schemas: the weights determine which requirements are represented in training, while preparation of the candidate pool influences how strongly repeated molecular identities enter those comparisons.

\section{Discussion}
\label{sec:discussion}

The three applications considered here show how changing the preference pairs affects several aspects of the generated molecules at once. In the drug-like study, adding SA and size preferences retains larger molecules at nearly the same QED improvement as QED-only training. In carbon dioxide binding, changing the balance between SA and size comparisons retains larger candidates but produces smaller improvements in predicted binding and synthesizability. In energetic materials, adding SA preferences improves the SA distribution but produces more repeated proposals than velocity-only training. The response of the primary property alone therefore does not establish whether the generated molecules also meet the other requirements or supply enough distinct candidates for further evaluation.

The preference dataset explains why the response depends on more than the weights. The percentile threshold determines which molecules supply secondary comparisons, whereas the weights determine how many of those comparisons enter training. In the drug-like percentile study, the weights were unchanged, but changing the threshold altered the final QED distribution. Giving a property a larger weight therefore increases its share of pairs without specifying how much that property will change in the generated molecules. The outcome also depends on which candidates are available and on relationships among their properties. A molecule can be preferred when a pair is ranked by one property and rejected when another property is considered. Keeping these comparisons separate allows the model to learn from competing requirements without first combining them into a single molecular score.

The examples supplied to training also change during iteration. After each meta-epoch, the model generates new candidates from which we construct new preference pairs, even when the weights remain fixed. The offline controls, which reuse their initial pairs, do not reproduce the same response under the tested training allocations. The iterative procedure also refreshes the reference model, so this comparison does not isolate which of those two changes accounts for the difference. Autonomous weighting then adjusts the proportions of the newly constructed pairs using feedback from the generated properties. Its contribution must be assessed against the fixed-weight response from the same starting model and target.

The number of distinct candidates matters alongside their predicted properties. Repeatedly generating a favorable molecule can consume a substantial part of a fixed generation budget without providing additional structures for screening. Removing duplicate structures before constructing pairs changes the examples used for the next model update, and the recorded comparison shows less repetition in subsequent generations. This procedure acts within the current candidate pool; the same molecule can still appear in a later meta-epoch, and different molecules can share a scaffold. Memory-assisted molecular reinforcement learning instead uses previously explored structures to discourage repeated sampling of similar regions across training.~\cite{blaschke2020memory} These procedures may be complementary, although comparing them is outside the scope of the present work. Uniqueness is also more limited than structural diversity or novelty relative to the training data. Molecular-generation benchmarks such as MOSES evaluate these quantities separately.~\cite{polykovskiy2020moses} The supplementary drug-like projections (Fig.~\ref{fig:si_pharma_umap_full}) show a redistribution of sampled structures, but their two-dimensional distances cannot quantify chemical dissimilarity.

Autonomous weighting adds another level of control because the feedback acts on the properties of the generated population while the model still learns from comparisons between individual molecules. After each meta-epoch, feedback from the generated properties and specified targets changes how many QED and SA pairs, or performance and stability schema pairs, enter the next training dataset; the criteria used to choose the preferred molecule within each pair remain explicit. This distinction helps explain the different responses in the two target studies. In the drug-like example, the fixed schema already concentrates generation in a favorable QED--SA region, and feedback mainly increases the relative concentration of higher-QED molecules within it. In the energetic material example, changing the balance between complete schemas produces more pronounced changes in the reported performance-stability ranges. The response therefore depends on both the feedback target and the chemical comparisons whose weights can change. The joint distributions and density contours show how those changes are expressed across the generated molecules, beyond the population statistics used to update the weights.

QED and SA are calculated from molecular structures, whereas the carbon dioxide capture and energetic material studies use learned surrogates to evaluate the large candidate pools needed for iterative training. The information required from an evaluator depends on its role: directional comparisons use the ordering of two molecules, while feedback toward a numerical target also uses the magnitude of a predicted property relative to that target. The selected $\mathrm{CO_2}$ structures evaluated with DFT provide a complementary physical measure of the binding response. Their mean DFT binding enthalpies become more favorable from the first to the fourth meta-epoch for each of the three reported training conditions, consistent with the direction pursued using the surrogate. Fast property predictions and detailed calculations for selected molecules thus serve different stages of the same discovery process. Studies of surrogate model disagreement and active learning likewise emphasize the importance of how property models behave across the chemistry encountered during molecular optimization.~\cite{langevin2022explaining,ullberg2026active}

These studies also show why concentrating generation in a favorable region can be useful even when the starting model already samples it to some extent. Proposing molecules with favorable predicted properties more often can help prioritize candidates for costly calculations or experiments within a fixed generation budget. The usefulness of that shift also depends on retaining distinct structures for further study, as illustrated by the uniqueness trajectories and by the effect of removing duplicate candidates before constructing preference pairs. The framework addresses these considerations in sequence: the starting model supplies molecular alternatives, the schema translates design requirements into comparisons, and each meta-epoch renews those comparisons using the molecules then being generated. Autonomous feedback can further adjust their relative emphasis as the generated properties change. Across drug-like molecules, carbon dioxide binding sites, and energetic materials, this construction allows several chemical objectives to shape the proposed molecules while keeping the origin of each training preference clear.

\section*{Methods}
\label{sec:methods}

\subsection*{Design of the molecular preference comparisons}

The experiments examine how the construction of preference data influences the molecules produced during training. We consider which properties determine the preferred molecule in each pair, which candidates are eligible for those comparisons, and how the resulting pairs are combined. Comparing single-property and weighted schemas tests how adding secondary objectives changes the response to the primary property. Comparing iterative and offline training tests whether renewing the candidate molecules and reference model changes that response, while comparing fixed and autonomous weights tests the effect of adapting the balance of preference pairs to specified targets. Each comparison uses a common model preparation within its own study, as described below. The generation budgets and starting models differ between some applications and experiments, so comparisons across those studies require the corresponding preparation and training settings to be considered together.

\begin{table}[H]
\centering
\caption{\textbf{Experimental comparisons and corresponding figures}. Each row identifies the training conditions and the measurements shown. Figures numbered S appear in the Supplementary Information.}
\label{tab:summary}
\small
\setlength{\tabcolsep}{4pt}
\renewcommand{\arraystretch}{1.1}
\begin{tabularx}{\linewidth}{@{}>{\raggedright\arraybackslash}p{0.14\linewidth}>{\raggedright\arraybackslash}X>{\raggedright\arraybackslash}X>{\raggedright\arraybackslash}p{0.14\linewidth}@{}}
\toprule
Study & Training comparison & What is shown & Figures \\
\midrule
Drug-like, directional & QED-only IDPO; QED:SA:size IWSDPO; WSDPO controls using pairs constructed once. & Final QED, SA, and size distributions for all methods; iterative QED and size trajectories. SI follows IWSDPO populations. & Fig.~\ref{fig:druglike_fixed}a--e\newline Fig.~\ref{fig:si_pharma_umap_full} \\
Drug-like, percentile & IWSDPO with fixed QED:SA:size weights while the primary-property threshold $p$ varies. & Final QED, SA, and size distributions for each secondary-pair threshold. & Fig.~\ref{fig:si_pharma_percentiles} \\
$\mathrm{CO_2}$ binding & Enthalpy-only training; enthalpy + SA; size schemas A and B. & Predicted binding, SA, size, uniqueness, validity, and ring trajectories; DFT binding for the three evaluated groups. & Fig.~\ref{fig:co2}a--h \\
Energetic, fixed weights & Velocity-only; velocity + SA; mixed schema at $p=0.5$, $0.6$, and $0.7$. & Final velocity, SA, and structural distributions and uniqueness. SI shows starting descriptors. & Fig.~\ref{fig:energetic_fixed}a--f\newline Fig.~\ref{fig:si_x38k} \\
Drug-like, target & IWSDPO versus AWSDPO; SI includes single-score controls and feedback-coefficient variants. & Joint QED--SA endpoints, difference map, and trajectory; SI shows score controls and coefficient sensitivity. & Fig.~\ref{fig:druglike_targets}a--f\newline Figs.~\ref{fig:si_adaptive_methods}--\ref{fig:si_adaptive_parameters} \\
Energetic, target & IWSDPO versus AWSDPO at targets A--C; SI includes a composite-score control. & Performance--stability trajectory and final density contours; SI shows the control contour. & Fig.~\ref{fig:energetic_targets}a--d\newline Fig.~\ref{fig:si_energetic_composite} \\
Duplicate handling & Target-directed energetic runs with repeated canonical molecules retained or removed before pairing. & Uniqueness over successive meta-epochs. & Fig.~\ref{fig:adaptive_duplicates} \\
\bottomrule
\end{tabularx}
\end{table}

The following sections describe the chemical language model, preference construction, objective functions, and principal training settings. The Supplementary Information provides the architecture comparison, details of the common energetic material preparation, and the preference scores and settings used in the target-directed controls.

\subsection*{Model architecture, pretraining, and fine-tuning}

We use $\chi$hem-GPT-2, a decoder-only chemical language model based on the $\chi$hem-GPT architecture.~\cite{salij2026generative} The model contains 12 causally masked transformer layers with an embedding dimension of 512, rotary position embeddings (RoPE),~\cite{su2024roformer} and SwiGLU feedforward activations.~\cite{shazeer2020glu} It predicts tokens in GroupSELFIES, a fragment-based molecular representation,~\cite{cheng2023group} using the vocabulary-construction approach of the preceding model. Supplementary Section~\ref{sec:si_model_arch} compares positional embeddings and activation functions in a smaller model and provides the basis for these choices. 

Pretraining uses the same eight-million-molecule subset of SAFE employed in the preceding $\chi$hem-GPT study.~\cite{noutahi2024gotta,salij2026generative} Training is distributed across eight NVIDIA A100 GPUs on two nodes, with a local batch size of 128 and a base learning rate of $5\times10^{-4}$. The learning rate increases linearly during the first $20\%$ of training and then decreases linearly to zero. We use Adam~\cite{kingma2014adam} with AMSGrad~\cite{j.2018on} and decoupled weight decay of $0.1$.~\cite{loshchilov2017fixing} After pretraining, supervised fine-tuning adapts the model to each application using the same general next-token-prediction procedure, a base learning rate of $10^{-4}$, and no warmup. This preparation establishes the initial molecular distributions from which the subsequent preference comparisons are constructed.

For the drug-like application, supervised fine-tuning uses a SAFE subset with $\mathrm{QED}\geq0.7$. For the $\mathrm{CO_2}$-binding application, the fine-tuning data involve amine-containing molecules after $\mathrm{CO_2}$ binding.~\cite{davis2024design} An amine with several binding sites can produce several bound structures with different enthalpies. We refer to the unbound amine as the parent and to each bound structure as a child. Training on the children associates a generated structure with a particular binding configuration, while reversing the binding transformation recovers the corresponding parent. Binding enthalpy is predicted from the child SMILES representation using a Chemprop message-passing model.~\cite{heid2023chemprop} We use lower predicted binding enthalpy as a directional preference to test control over binding at the molecular site. Greater heavy atom count provides a separate structural preference, allowing us to examine whether weighted comparisons can retain molecular size as binding enthalpy and SA score improve.

For energetic materials, supervised fine-tuning uses AL-38K, a dataset of approximately $38,000$ molecules assembled through Bayesian active learning.~\cite{ullberg2026active} For AL-38K, detonation velocity was calculated using the CHEETAH thermochemical code~\cite{fried1994cheetah}. These values serve as training labels for a Chemprop surrogate model that predicts detonation velocity for generated molecules throughout this study.

\subsection*{Molecular generation, property evaluation, and repeated outputs}

Molecules are generated autoregressively by sampling successive chemical tokens. The target-directed studies use a sampling temperature of $T=1$, with inference distributed and batched across four NVIDIA A100 GPUs. Start and end tokens delimit each generated sequence, which is decoded from GroupSELFIES and converted to a molecular graph and canonical SMILES. Failed conversions are counted as invalid outputs. We evaluate graph-based properties, including heavy atom counts, using RDKit.~\cite{rdkitsoftware} QED~\cite{bickerton2012quantifying} and SA score~\cite{ertl2009estimation} provide molecular descriptors for directing training. They characterize druglikeness and predicted synthesizability through their underlying descriptor definitions.

To distinguish successful molecular generation from repeated proposals, we evaluate validity and uniqueness before removing duplicates for preference construction. Validity is the fraction of generated sequences that produce valid molecular structures, while uniqueness is the fraction of valid outputs corresponding to distinct molecular identities. For $N_{\mathrm{gen}}$ generated sequences, $N_{\mathrm{valid}}$ valid outputs, and $N_{\mathrm{distinct}}$ distinct identities among those valid outputs, we calculate validity and uniqueness as
\begin{equation}
V=\frac{N_{\mathrm{valid}}}{N_{\mathrm{gen}}},\qquad
U=\frac{N_{\mathrm{distinct}}}{N_{\mathrm{valid}}}.
\end{equation}
Aggregate property statistics exclude invalid outputs unless stated otherwise. A larger $U$ means that fewer valid outputs repeat a molecular identity within the generation budget. Additional information about the chemistry of those distinct molecules comes from heavy atom counts, ring counts, and property distributions, since uniqueness alone does not measure their structural separation.

In the target-directed studies, repeated canonical SMILES are removed before preference pairs are constructed. This procedure removes repeated identities from the available candidates, while allowing a molecule to participate in comparisons for more than one objective. A candidate can therefore contribute to both a QED comparison and an SA comparison without being duplicated in the initial candidate list. The duplicate-handling comparison holds the remaining training setup fixed for its highlighted pair of runs and measures uniqueness in subsequently generated molecules (Fig.~\ref{fig:adaptive_duplicates}).

\subsection*{Construction of preference pairs and model training}
\label{sec:preference_methods}

For each property, valid molecules are ranked according to the favorable direction of change or their proximity to a specified target. The ranked list is divided into preferred and rejected halves, and molecules at corresponding positions in the two halves form a pair. For example, in a list of ten molecules ordered from most to least favorable, ranks 1 and 6 form the first pair, ranks 2 and 7 form the second, and so forth. Pairs with identical values of the comparison property are discarded. The property ordering thus determines which molecular sequence is preferred in each pair, without requiring a separate learned model to assign rewards.

A weighted schema combines a primary comparison with one or more secondary comparisons. Primary comparisons use the full set of valid candidates. For secondary comparisons, candidates must also meet a percentile threshold $p$ in the primary-property ranking, ordered in its favorable direction. Setting $p=0.5$ retains the half with the most favorable primary-property values, whereas $p=0$ allows all valid candidates to be considered. Each secondary property then determines the preferred molecule among pairs drawn from that eligible group. Increasing $p$ focuses secondary comparisons on candidates with more favorable primary-property values, while reducing the number of candidates from which those pairs can be constructed.

The pairs constructed for each property are subsampled and combined in the proportions specified by their weights. The available pair counts limit the total dataset size. For example, if molecular size and a second property each supply 100 pairs but have weights 1 and 2, respectively, the combined dataset contains 50 size pairs and 100 pairs for the second property. The combined dataset is shuffled before training. Several complete schemas can also contribute pairs, with a meta-weight controlling the contribution of each schema relative to the others. Property weights therefore balance comparisons within a schema, while meta-weights balance complete schemas. In the drug-like target experiment, AWSDPO updates the QED and SA property weights within one schema. In the energetic materials target experiment, it updates the meta-weights between the performance and stability schemas while retaining each schema's internal property weights.

When comparing schemas, we fix the number of generated candidates because generation and property evaluation are important costs of constructing the preference data. The number of accepted pairs can nevertheless differ because of the percentile restriction, discarded ties, and the number of pairs available for each weighted property. Equal generation counts therefore control candidate sampling without guaranteeing equal numbers of optimizer steps or equal total computation. The offline drug-like controls additionally vary the amount of initial generation and the number of training passes. These comparisons provide separate reference points for evaluating iterative renewal under the generation and training allocations used in the study.

For preferred and rejected molecular token sequences $y_c$ and $y_r$, training minimizes the reference-based, length-normalized DPO objective
\begin{equation}
\mathcal{L}(y_c,y_r)
=-\log\sigma\!\left[
\frac{\gamma}{|y_c|}
\log\frac{\pi_\theta(y_c\mid x)}{\pi_{\mathrm{ref}}(y_c\mid x)}
-
\frac{\gamma}{|y_r|}
\log\frac{\pi_\theta(y_r\mid x)}{\pi_{\mathrm{ref}}(y_r\mid x)}
\right],
\label{eq:dpo_loss}
\end{equation}
where $\pi_\theta$ is the probability assigned by the model being trained, with parameters $\theta$, and $\pi_{\mathrm{ref}}$ is the corresponding probability under the frozen reference model. The input $x$ denotes the prompt, $|y|$ is the number of tokens in a molecular sequence, $\sigma$ is the logistic sigmoid, and $\gamma$ sets the scale of the preference comparison. DPO provides the preference-learning objective,~\cite{rafailov2023direct} while sequence-length normalization follows the motivation of length-normalized preference objectives.~\cite{meng2024simpo} The probabilities under the reference model are retained explicitly in Eq.~\ref{eq:dpo_loss}; the resulting objective therefore differs from a reference-free formulation. The target-directed experiments use empty prompts.

At the start of each iterative cycle, a copy of the current model is retained as the frozen reference, and the current model supplies the candidate molecules. Training then updates the model using the preference pairs constructed from those candidates. The next cycle repeats generation and preference construction with the updated model and a renewed reference.~\cite{pang2024iterative} Unless a control is stated otherwise, the property-balancing experiments use four meta-epochs, with $8,192$ generated candidates and one training epoch per meta-epoch. The number of meta-epochs is set for each comparison, and the reported final population is the one generated after the last scheduled cycle; training is not stopped according to convergence of the DPO loss. The target-directed studies use $2^{14} = 16,384$ generations per meta-epoch, DPO scale $\gamma=0.1$, batch size 128, learning rate $10^{-4}$, and Adam with AMSGrad and decoupled weight decay of $0.1$. The property-balancing studies also use a DPO learning rate of $10^{-4}$, with their remaining settings determined by the study-specific configurations.

The model preparation preceding these cycles differs between study groups. In the initial drug-like and $\mathrm{CO_2}$ studies, iterative preference training starts from the supervised model. The initial energetic material comparisons additionally share a DPO stage using XPref-31K. The target-directed studies prepare their models using supervised fine-tuning and a shared initial DPO stage before the final iterative stage. Fixed and autonomous comparisons within a target-directed study therefore start from the same preparation, while the initial property-balancing and target-directed studies need to be interpreted using their respective starting models.

\subsection*{Autonomous weight updates}
\label{sec:adaptive_methods}

Autonomous weighting uses properties of newly generated molecules to set the preference weights for the next meta-epoch. Each updated weight is associated with a metric and a target specified before training. After a meta-epoch, the statistic calculated from the latest generated molecules is compared with its target and with the same statistic from the preceding population. These values are normalized before calculating the feedback terms for the autonomous branch of Eq.~(\ref{eq:weight_update}):
\begin{equation}
d_{ij}=\hat p^{\mathrm{curr}}_{i,j}-\hat t_j,\qquad
\Delta_{ij}=\hat p^{\mathrm{prev}}_{i,j}-\hat p^{\mathrm{curr}}_{i,j}.
\label{eq:feedback_quantities}
\end{equation}
Here, $\hat p^{\mathrm{curr}}_{i,j}$ and $\hat p^{\mathrm{prev}}_{i,j}$ are the normalized statistics for metric $j$ from the two most recently generated populations, and $\hat t_j$ is its normalized target. The index $i$ labels the next training cycle: its weight is set using measurements available before that cycle. Consequently, $d_{ij}>0$ means the latest statistic exceeds its target, while $\Delta_{ij}>0$ means that the statistic decreased relative to the previous population. Depending on the study, the update changes property weights within one schema or meta-weights between schemas. It alters the proportions of comparison pairs used in training without changing how the preferred molecule is chosen within a pair. Additional target-directed settings are provided in Supplementary Section~\ref{sec:si_adaptive_methods}.

\subsection*{DFT evaluation of CO$_2$ binding amine molecules}

The $\mathrm{CO_2}$ calculation set evaluates selected generated child molecules directly with density functional theory (DFT) and compares their binding enthalpies and synthetic accessibility (SA) scores after the first and fourth completed meta-epochs. These are the same selected molecules associated with the surrogate evaluation. Following the methodology described by Davis et al.,~\cite{davis2024design} molecular geometries were initially generated using RDKit~\cite{RDKIT,Riniker2015} and subsequently minimized using GFN2-xTB,~\cite{GFN2-xTB} followed by DFT geometry optimizations and harmonic frequency calculations using Gaussian 16 code~\cite{Gaussian16} at the B3LYP/6-311+G(d,p) level of theory.~\cite{Yang1986,Becke1993,Clark1983,Spitznagel1987,Krishnan1980,McLean1980,Becke1988,Lee1988,Stephens1994} Parent structures were then generated from the optimized children by removing the carbamic acid group from the binding site, and the same geometry optimization procedure was then followed. $\mathrm{CO_2}$ binding enthalpies were calculated from the enthalpy difference between the $\mathrm{CO_2}$-bound child structure and its corresponding unbound parent and isolated $\mathrm{CO_2}$ molecule. After removing duplicate generated structures, we retained only parent–child pairs with converged calculations and consistent elemental compositions. 67 molecules out of a total of 1,119 were discarded from epoch 1 and 25 molecules out of a total of 356 were discarded from epoch 4, due to issues such as inconsistency between parent and child structures after geometry optimization.

\section*{Data and software availability}

The core model-training and benchmarking workflows are provided in release 0.2.1 of \href{https://github.com/lanl/Transform-Your-World}{\textcolor{RoyalBlue}{Transform Your World}}. Model weights before and after preference training, configuration files, datasets, and associated artifacts for the target-directed drug-like study are provided in the \href{https://doi.org/10.5281/zenodo.22694082}{Zenodo archive, DOI: 10.5281/zenodo.22694082}. 

\section*{Author contributions}

W.K.K., C.S., and I.M. conceived the project. A.S. trained and fine-tuned the GPT models under guidance  from C.G.C. and W.K.K., and performed benchmarking analysis. A.S., R.S.U., and W.K.K. developed the chemical property surrogate models. T.A.C. and M.C.D. performed the density functional theory calculations and analysis for the carbon capture case study. A.S. and W.K.K. wrote the manuscript with inputs from T.A.C., R.S.U., M.C.D.,  R.C.F., E.F.H., C. S., I.M., and C.G.C. The overall development of the computational framework was supervised by I.M., C.G.C., and W.K.K.

\section*{Funding}

Research presented in this article was supported by the Laboratory Directed Research and Development program of Los Alamos National Laboratory under project number LDRD 20250006DR. This research used resources provided by the Los Alamos National Laboratory Institutional Computing Program and this work was performed, in part, at the Center for Integrated Nanotechnologies, an Office of Science User Facility operated for the U.S. Department of Energy (DOE) Office of Science.  Los Alamos National Laboratory, an affirmative action equal opportunity employer, is managed by Triad National Security, LLC for the U.S. Department of Energy's NNSA, under contract 89233218CNA000001. 

\FloatBarrier
\bibliographystyle{achemso}
\bibliography{refs}

@article{davis2024design,
  title = {Design of active sites for amine-functionalized direct air capture materials using integrated high-throughput calculations and machine learning},
  author = {Davis, Megan C. and Kort-Kamp, Wilton J. M. and Matanovic, Ivana and Zelenay, Piotr and Holby, Edward F.},
  journal = {Communications Chemistry},
  volume = {9},
  pages = {12},
  year = {2026},
  doi = {10.1038/s42004-025-01819-1},
  url = {https://www.nature.com/articles/s42004-025-01819-1}
}

@article{ullberg2026active,
  title = {Active Learning for Generalizable Detonation Performance Prediction of Energetic Materials},
  author = {Ullberg, R. Seaton and Davis, Megan C. and Schroeder, Jeremy N. and Salij, Andrew H. and Cawkwell, M. J. and Snyder, Christopher J. and Kort-Kamp, Wilton J. M. and Matanovic, Ivana},
  journal = {Chemistry of Materials},
  volume = {38},
  number = {13},
  pages = {6857--6872},
  year = {2026},
  doi = {10.1021/acs.chemmater.6c01049},
  url = {https://doi.org/10.1021/acs.chemmater.6c01049}
}

@article{ertl2009estimation,
  title = {Estimation of synthetic accessibility score of drug-like molecules based on molecular complexity and fragment contributions},
  author = {Ertl, Peter and Schuffenhauer, Ansgar},
  journal = {Journal of Cheminformatics},
  volume = {1},
  pages = {8},
  year = {2009},
  doi = {10.1186/1758-2946-1-8},
  url = {https://link.springer.com/article/10.1186/1758-2946-1-8}
}

@article{blaschke2020memory,
  title = {Memory-assisted reinforcement learning for diverse molecular de novo design},
  author = {Blaschke, Thomas and Engkvist, Ola and Bajorath, J{\"u}rgen and Chen, Hongming},
  journal = {Journal of Cheminformatics},
  volume = {12},
  pages = {68},
  year = {2020},
  doi = {10.1186/s13321-020-00473-0},
  url = {https://link.springer.com/article/10.1186/s13321-020-00473-0}
}

@article{polykovskiy2020moses,
  title = {Molecular Sets ({MOSES}): A Benchmarking Platform for Molecular Generation Models},
  author = {Polykovskiy, Daniil and Zhebrak, Alexander and Sanchez-Lengeling, Benjamin and Golovanov, Sergey and Tatanov, Oktai and Belyaev, Stanislav and Kurbanov, Rauf and Artamonov, Aleksey and Aladinskiy, Vladimir and Veselov, Mark and Kadurin, Artur and Johansson, Simon and Chen, Hongming and Nikolenko, Sergey and Aspuru-Guzik, Al{\'a}n and Zhavoronkov, Alex},
  journal = {Frontiers in Pharmacology},
  volume = {11},
  pages = {565644},
  year = {2020},
  doi = {10.3389/fphar.2020.565644},
  url = {https://doi.org/10.3389/fphar.2020.565644}
}

@article{salij2026generative,
  title = {Generative Chemical Language Models for Energetic Materials Discovery},
  author = {Salij, Andrew and Ullberg, R. Seaton and Davis, Megan C. and Cawkwell, Marc J. and Snyder, Christopher J. and Garcia Cardona, Cristina and Matanovic, Ivana and Kort-Kamp, Wilton J. M.},
  journal = {Journal of Chemical Information and Modeling},
  volume = {66},
  number = {17},
  pages = {10648--10660},
  year = {2026},
  doi = {10.1021/acs.jcim.6c01013},
  url = {https://doi.org/10.1021/acs.jcim.6c01013}
}

@article{heid2023chemprop,
  title = {Chemprop: A Machine Learning Package for Chemical Property Prediction},
  author = {Heid, Esther and Greenman, Kevin P. and Chung, Yunsie and Li, Shih-Cheng and Graff, David E. and Vermeire, Florence H. and Wu, Haoyang and Green, William H. and McGill, Charles J.},
  journal = {Journal of Chemical Information and Modeling},
  volume = {64},
  number = {1},
  pages = {9--17},
  year = {2024},
  doi = {10.1021/acs.jcim.3c01250},
  url = {https://doi.org/10.1021/acs.jcim.3c01250}
}

@article{langevin2022explaining,
  title = {Explaining and avoiding failure modes in goal-directed generation of small molecules},
  author = {Langevin, Maxime and Vuilleumier, Rodolphe and Bianciotto, Marc},
  journal = {Journal of Cheminformatics},
  volume = {14},
  pages = {20},
  year = {2022},
  doi = {10.1186/s13321-022-00601-y},
  url = {https://link.springer.com/article/10.1186/s13321-022-00601-y}
}

@article{rafailov2023direct,
  title={Direct preference optimization: Your language model is secretly a reward model},
  author={Rafailov, Rafael and Sharma, Archit and Mitchell, Eric and Manning, Christopher D and Ermon, Stefano and Finn, Chelsea},
  journal={Advances in neural information processing systems},
  volume={36},
  pages={53728--53741},
  year={2023}
}

@article{lambert2024tulu,
  title={Tulu 3: Pushing frontiers in open language model post-training},
  author={Lambert, Nathan and Morrison, Jacob and Pyatkin, Valentina and Huang, Shengyi and Ivison, Hamish and Brahman, Faeze and Miranda, Lester James V and Liu, Alisa and Dziri, Nouha and Lyu, Shane and others},
  journal={arXiv preprint arXiv:2411.15124},
  year={2024}
}

@article{ji2025toward,
  title={Toward Closed-loop Molecular Discovery via Language Model, Property Alignment and Strategic Search},
  author={Ji, Junkai and Yang, Zhangfan and Xu, Dong and Bai, Ruibin and Li, Jianqiang and Hou, Tingjun and Zhu, Zexuan},
  journal={arXiv preprint arXiv:2512.09566},
  year={2025}
}

@article{becht2019dimensionality,
  title={Dimensionality reduction for visualizing single-cell data using UMAP},
  author={Becht, Etienne and McInnes, Leland and Healy, John and Dutertre, Charles-Antoine and Kwok, Immanuel WH and Ng, Lai Guan and Ginhoux, Florent and Newell, Evan W},
  journal={Nature biotechnology},
  volume={37},
  number={1},
  pages={38--44},
  year={2019},
  publisher={Nature Publishing Group}
}

@article{ruili2026,
    author = {Li, Ruili and Zhang, Shuoqi and Tang, Qingli and Mao, Qingqing and Das, Ritankar and Qi, Rui and Zhu, Beien and Gao, Yi},
    title = {Generative intelligence explores the chemical space of ten million catalysts},
    journal = {Chemical Science},
    volume = {17},
    number = {26},
    pages = {12996-13006},
    year = {2026},
    month = {07},
    issn = {2041-6520},
    doi = {10.1039/d6sc01469k},
    url = {https://doi.org/10.1039/d6sc01469k},
    eprint = {https://pubs.rsc.org/sc/article-pdf/17/26/12996/12474271/d6sc01469k.pdf},
}

@article{gawehn2016deep,
  title={Deep learning in drug discovery},
  author={Gawehn, Erik and Hiss, Jan A and Schneider, Gisbert},
  journal={Molecular informatics},
  volume={35},
  number={1},
  pages={3--14},
  year={2016},
  publisher={Wiley Online Library}
}

@article{ouyang2022training,
  title={Training language models to follow instructions with human feedback},
  author={Ouyang, Long and Wu, Jeffrey and Jiang, Xu and Almeida, Diogo and Wainwright, Carroll and Mishkin, Pamela and Zhang, Chong and Agarwal, Sandhini and Slama, Katarina and Ray, Alex and others},
  journal={Advances in neural information processing systems},
  volume={35},
  pages={27730--27744},
  year={2022}
}

@article{lee2025genmol,
  title={Genmol: A drug discovery generalist with discrete diffusion},
  author={Lee, Seul and Kreis, Karsten and Veccham, Srimukh Prasad and Liu, Meng and Reidenbach, Danny and Peng, Yuxing and Paliwal, Saee and Nie, Weili and Vahdat, Arash},
  journal={arXiv preprint arXiv:2501.06158},
  year={2025}
}

@inproceedings{wadell2025scaling,
  title={Scaling Foundation Models for Molecular Chemistry},
  author={Wadell, Alexius and Bhutani, Anoushka and Viswanathan, Venkatasubramanian},
  booktitle={AI4X 2025 International Conference}
}

@article{liao2024words,
  title={From words to molecules: A survey of large language models in chemistry},
  author={Liao, Chang and Yu, Yemin and Mei, Yu and Wei, Ying},
  journal={arXiv preprint arXiv:2402.01439},
  year={2024}
}

@article{wang2024reinforcement,
  title={Reinforcement learning enhanced llms: A survey},
  author={Wang, Shuhe and Zhang, Shengyu and Zhang, Jie and Hu, Runyi and Li, Xiaoya and Zhang, Tianwei and Li, Jiwei and Wu, Fei and Wang, Guoyin and Hovy, Eduard},
  journal={arXiv preprint arXiv:2412.10400},
  year={2024}
}

@article{zhang2025reasoning,
  title={Reasoning-Driven Retrosynthesis Prediction with Large Language Models via Reinforcement Learning},
  author={Zhang, Situo and Li, Hanqi and Chen, Lu and Zhao, Zihan and Lin, Xuanze and Zhu, Zichen and Chen, Bo and Chen, Xin and Yu, Kai},
  journal={arXiv preprint arXiv:2507.17448},
  year={2025}
}

@article{pardo2026molorggpt,
  title={MolOrgGPT: De Novo Generation via Large Language Models and Reinforcement Learning},
  author={Pardo, Pablo Varas and Toledano, Oscar and Marcos-Ayuso, Guillermo and Quesada, David and Campillo, Nuria E},
  journal={Journal of Chemical Information and Modeling},
  year={2026},
  publisher={ACS Publications}
}

@article{lin2025rlmollm,
  title={RLMolLM: Reinforcement Learning-Enhanced Language Model Framework for Inverse Molecular Design},
  author={Lin, Xiaobo and Bhowmik, Debsindhu and Kearney, Logan T and Naskar, Amit K},
  journal={Journal of Chemical Information and Modeling},
  volume={65},
  number={22},
  pages={12292--12304},
  year={2025},
  publisher={ACS Publications}
}

@article{elton2018applying,
  title={Applying machine learning techniques to predict the properties of energetic materials},
  author={Elton, Daniel C and Boukouvalas, Zois and Butrico, Mark S and Fuge, Mark D and Chung, Peter W},
  journal={Scientific reports},
  volume={8},
  number={1},
  pages={9059},
  year={2018},
  publisher={Nature Publishing Group UK London}
}

@article{sun2025listwise,
  title={Listwise Direct Preference Optimization with Multi-Dimensional Preference Mixing},
  author={Sun, Yuhui and Wang, Xiyao and Li, Zixi and Ding, YiTian and Ling, Tianyang and Chen, Jialuo and Yu, Tianyi and Yuan, Zhenlong and Zhao, Jinman},
  journal={arXiv preprint arXiv:2506.19780},
  year={2025}
}

@article{xu2025multi,
  title={Multi-objective optimization in machine learning assisted materials design and discovery},
  author={Xu, Pengcheng and Ma, Yingying and Lu, Wencong and Li, Minjie and Zhao, Wenyue and Dai, Zhilong},
  journal={Journal of Materials Informatics},
  volume={5},
  number={2},
  pages={26},
  year={2025},
  publisher={OAE Publishing Inc.}
}

@article{rothfarb2026,
	author = {Rothfarb, Samuel and Davis, Megan C. and Matanovic, Ivana and Li, Baikun and Holby, Edward F. and Kort-Kamp, Wilton J. M.},
	date = {2026/05/25},
	doi = {10.1038/s41524-026-02139-1},
	id = {Rothfarb2026},
	isbn = {2057-3960},
	journal = {npj Computational Materials},
	number = {1},
	pages = {309},
	title = {Hierarchical Multi-agent Large Language Model Reasoning for Autonomous Heterogeneous Catalyst Discovery},
	url = {https://doi.org/10.1038/s41524-026-02139-1},
	volume = {12},
	year = {2026}
    }

@article{park2023preference,
title={Preference Optimization for Molecular Language Models},
author={Park, Ryan and Theisen, Ryan and Sahni, Navriti and Patek, Marcel and Cicho{\'n}ska, Anna and Rahman, Rayees},
year={2023}, eprint={2310.12304}, archivePrefix={arXiv}, url={https://arxiv.org/abs/2310.12304}}

@article{gunantara2018review,
  title={A review of multi-objective optimization: Methods and its applications},
  author={Gunantara, Nyoman},
  journal={Cogent engineering},
  volume={5},
  number={1},
  pages={1502242},
  year={2018},
  publisher={Taylor \& Francis}
}

@article{shazeer2020glu,
  title={Glu variants improve transformer},
  author={Shazeer, Noam},
  journal={arXiv preprint arXiv:2002.05202},
  year={2020}
}

@article{bickerton2012quantifying,
  title={Quantifying the chemical beauty of drugs},
  author={Bickerton, G Richard and Paolini, Gaia V and Besnard, J{\'e}r{\'e}my and Muresan, Sorel and Hopkins, Andrew L},
  journal={Nature chemistry},
  volume={4},
  number={2},
  pages={90--98},
  year={2012},
  publisher={Nature Publishing Group UK London}
}

@article{bou2024acegen,
  title={ACEGEN: Reinforcement learning of generative chemical agents for drug discovery},
  author={Bou, Albert and Thomas, Morgan and Dittert, Sebastian and Navarro, Carles and Majewski, Maciej and Wang, Ye and Patel, Shivam and Tresadern, Gary and Ahmad, Mazen and Moens, Vincent and others},
  journal={Journal of Chemical Information and Modeling},
  volume={64},
  number={15},
  pages={5900--5911},
  year={2024},
  publisher={ACS Publications}
}

@article{li2026agentic,
  title={Agentic reinforcement learning empowers next-generation chemical language models for molecular design and synthesis},
  author={Li, Hao and Cao, He and Peng, Shenyao and Liu, Zijing and Feng, Bin and Wang, Yu and Yan, Zhiyuan and Tian, Yonghong and Li, Yu and Yuan, Li},
  journal={arXiv preprint arXiv:2601.17687},
  year={2026}
}

@article{thomas2025reinforce,
  title={REINFORCE-ING Chemical Language Models for Drug Discovery},
  author={Thomas, Morgan and Bou, Albert and G{\'o}mez-Tamayo, Jose Carlos and Tresadern, Gary and Ahmad, Mazen and De Fabritiis, Gianni},
  journal={Journal of Chemical Information and Modeling},
  volume={65},
  number={23},
  pages={12752--12763},
  year={2025},
  publisher={ACS Publications}
}

@article{cavanagh2026smileyllama,
title={{SmileyLlama}: modifying large language models for directed chemical space exploration},
author={Cavanagh, Joseph M. and Sun, Kunyang and Gritsevskiy, Andrew and Bagni, Dorian and Wang, Yingze and Bannister, Thomas D. and Head-Gordon, Teresa},
journal={Nature Computational Science}, year={2026}, volume={6}, pages={856--869}, doi={10.1038/s43588-026-00986-y}}

@article{bastodpobind,
  title={DPOBind: Ligand Generation Through Direct Preference Optimization of Chemical Language Models},
  author={Basto, Rafael Prado}
}

@article{kirsch2019improving,
  title={Improving generalization in meta reinforcement learning using learned objectives},
  author={Kirsch, Louis and van Steenkiste, Sjoerd and Schmidhuber, J{\"u}rgen},
  journal={arXiv preprint arXiv:1910.04098},
  year={2019}
}

@article{xu2020meta,
  title={Meta-gradient reinforcement learning with an objective discovered online},
  author={Xu, Zhongwen and van Hasselt, Hado P and Hessel, Matteo and Oh, Junhyuk and Singh, Satinder and Silver, David},
  journal={Advances in Neural Information Processing Systems},
  volume={33},
  pages={15254--15264},
  year={2020}
}

@article{leuschner2026scalarization,
title={The impact of reward scalarization and weight scheduling on optimization dynamics in multi-objective molecular design},
author={Leuschner, Lucas and Palomino-Hernandez, Oscar}, journal={Journal of Cheminformatics},
year={2026}, volume={18}, pages={118}, doi={10.1186/s13321-026-01273-8}, url={https://doi.org/10.1186/s13321-026-01273-8}}

@techreport{fried1994cheetah,
  title={Cheetah 1.0 users manual},
  author={Fried, Laurence E},
  year={1994},
  institution={Lawrence Livermore National Lab., CA (United States)}
}

@article{meng2024simpo,
  title={Simpo: Simple preference optimization with a reference-free reward},
  author={Meng, Yu and Xia, Mengzhou and Chen, Danqi},
  journal={Advances in Neural Information Processing Systems},
  volume={37},
  pages={124198--124235},
  year={2024}
}

@article{liu2024iterative,
  title={Iterative length-regularized direct preference optimization: A case study on improving 7b language models to gpt-4 level},
  author={Liu, Jie and Zhou, Zhanhui and Liu, Jiaheng and Bu, Xingyuan and Yang, Chao and Zhong, Han-Sen and Ouyang, Wanli},
  journal={arXiv preprint arXiv:2406.11817},
  year={2024}
}

@article{pang2024iterative,
  title={Iterative reasoning preference optimization},
  author={Pang, Richard Yuanzhe and Yuan, Weizhe and He, He and Cho, Kyunghyun and Sukhbaatar, Sainbayar and Weston, Jason},
  journal={Advances in Neural Information Processing Systems},
  volume={37},
  pages={116617--116637},
  year={2024}
}

@inproceedings{
j.2018on,
title={On the Convergence of Adam and Beyond},
author={Sashank J. Reddi and Satyen Kale and Sanjiv Kumar},
booktitle={International Conference on Learning Representations},
year={2018},
url={https://openreview.net/forum?id=ryQu7f-RZ},
}

@article{loshchilov2017fixing,
  title={Fixing weight decay regularization in adam},
  author={Loshchilov, Ilya and Hutter, Frank and others},
  journal={arXiv preprint arXiv:1711.05101},
  volume={5},
  number={5},
  pages={5},
  year={2017}
}

@misc{kingma2014adam,
      title={Adam: A Method for Stochastic Optimization}, 
      author={Diederik P. Kingma and Jimmy Ba},
      year={2017},
      eprint={1412.6980},
      archivePrefix={arXiv},
      primaryClass={cs.LG},
      url={https://arxiv.org/abs/1412.6980}, 
}

@article{madika2025artificial,
  title={Artificial intelligence for materials discovery, development and optimization},
  author={Madika, Benediktus and Saha, Aditi and Kang, Chaeyul and Buyantogtokh, Batzorig and Agar, Joshua and Wolverton, Chris M and Voorhees, Peter and Littlewood, Peter and Kalinin, Sergei and Hong, Seungbum},
  journal={ACS nano},
  volume={19},
  number={30},
  pages={27116--27158},
  year={2025},
  publisher={ACS Publications}
}

@article{ye2024novo,
  title={De novo drug design as GPT language modeling: large chemistry models with supervised and reinforcement learning},
  author={Ye, Gavin},
  journal={Journal of Computer-Aided Molecular Design},
  volume={38},
  number={1},
  pages={20},
  year={2024},
  publisher={Springer}
}

@inproceedings{hou2025novo,
  title={De novo molecular design enabled by direct preference optimization and curriculum learning},
  author={Hou, Junyu},
  booktitle={Joint European Conference on Machine Learning and Knowledge Discovery in Databases},
  pages={95--111},
  year={2025},
  organization={Springer}
}

@article{schulman2017proximal,
  title={Proximal policy optimization algorithms},
  author={Schulman, John and Wolski, Filip and Dhariwal, Prafulla and Radford, Alec and Klimov, Oleg},
  journal={arXiv preprint arXiv:1707.06347},
  year={2017}
}

@inproceedings{schulman2015trust,
  title={Trust region policy optimization},
  author={Schulman, John and Levine, Sergey and Abbeel, Pieter and Jordan, Michael and Moritz, Philipp},
  booktitle={International conference on machine learning},
  pages={1889--1897},
  year={2015},
  organization={PMLR}
}

@inproceedings{engstrom2019implementation,
  title={Implementation matters in deep rl: A case study on ppo and trpo},
  author={Engstrom, Logan and Ilyas, Andrew and Santurkar, Shibani and Tsipras, Dimitris and Janoos, Firdaus and Rudolph, Larry and Madry, Aleksander},
  booktitle={International conference on learning representations},
  year={2019}
}

@inproceedings{shengyi2022the37implementation,
  author = {Huang, Shengyi and Dossa, Rousslan Fernand Julien and Raffin, Antonin and Kanervisto, Anssi and Wang, Weixun},
  title = {The 37 Implementation Details of Proximal Policy Optimization},
  booktitle = {ICLR Blog Track},
  year = {2022},
  note = {https://iclr-blog-track.github.io/2022/03/25/ppo-implementation-details/},
  url  = {https://iclr-blog-track.github.io/2022/03/25/ppo-implementation-details/}
}

@misc{tu2025enhancingllmreasoningiterative,
      title={Enhancing LLM Reasoning with Iterative DPO: A Comprehensive Empirical Investigation}, 
      author={Songjun Tu and Jiahao Lin and Xiangyu Tian and Qichao Zhang and Linjing Li and Yuqian Fu and Nan Xu and Wei He and Xiangyuan Lan and Dongmei Jiang and Dongbin Zhao},
      year={2025},
      eprint={2503.12854},
      archivePrefix={arXiv},
      primaryClass={cs.CL},
      url={https://arxiv.org/abs/2503.12854}, 
}

@article{cheng2023group,
  title={Group SELFIES: a robust fragment-based molecular string representation},
  author={Cheng, Austin H and Cai, Andy and Miret, Santiago and Malkomes, Gustavo and Phielipp, Mariano and Aspuru-Guzik, Al{\'a}n},
  journal={Digital Discovery},
  volume={2},
  number={3},
  pages={748--758},
  year={2023},
  publisher={Royal Society of Chemistry}
}

@article{weininger1988smiles,
  title={SMILES, a chemical language and information system. 1. Introduction to methodology and encoding rules},
  author={Weininger, David},
  journal={Journal of chemical information and computer sciences},
  volume={28},
  number={1},
  pages={31--36},
  year={1988},
  publisher={ACS Publications}
}

@article{bagal2021molgpt,
  title={MolGPT: molecular generation using a transformer-decoder model},
  author={Bagal, Viraj and Aggarwal, Rishal and Vinod, PK and Priyakumar, U Deva},
  journal={Journal of chemical information and modeling},
  volume={62},
  number={9},
  pages={2064--2076},
  year={2021},
  publisher={ACS Publications}
}

@article{su2024roformer,
  title={Roformer: Enhanced transformer with rotary position embedding},
  author={Su, Jianlin and Ahmed, Murtadha and Lu, Yu and Pan, Shengfeng and Bo, Wen and Liu, Yunfeng},
  journal={Neurocomputing},
  volume={568},
  pages={127063},
  year={2024},
  publisher={Elsevier}
}

@article{noutahi2024gotta,
  title={Gotta be SAFE: a new framework for molecular design},
  author={Noutahi, Emmanuel and Gabellini, Cristian and Craig, Michael and Lim, Jonathan SC and Tossou, Prudencio},
  journal={Digital Discovery},
  volume={3},
  number={4},
  pages={796--804},
  year={2024},
  publisher={Royal Society of Chemistry}
}

@article{groom2016cambridge,
  title={The Cambridge structural database},
  author={Groom, Colin R and Bruno, Ian J and Lightfoot, Matthew P and Ward, Suzanna C},
  journal={Structural Science},
  volume={72},
  number={2},
  pages={171--179},
  year={2016},
  publisher={International Union of Crystallography}
}

@article{tingle2023zinc,
  title={ZINC-22--- A free multi-billion-scale database of tangible compounds for ligand discovery},
  author={Tingle, Benjamin I and Tang, Khanh G and Castanon, Mar and Gutierrez, John J and Khurelbaatar, Munkhzul and Dandarchuluun, Chinzorig and Moroz, Yurii S and Irwin, John J},
  journal={Journal of chemical information and modeling},
  volume={63},
  number={4},
  pages={1166--1176},
  year={2023},
  publisher={ACS Publications}
}

@misc{rdkitsoftware,
	author = {{RDKit development team}},
	title = {RDKit (v 2025.3.12)},
	year = {2025},
	url = {https://github.com/rdkit/rdkit},
}

@software{RDKIT,
author = {Greg Landrum and 
          Paolo Tosco and
          Brian Kelley and
          Ricardo Rodriguez and
          David Cosgrove and
          Riccardo Vianello and
          sriniker and
          Peter Gedeck and
          Gareth Jones and
          Eisuke Kawashima and
          NadineSchneider and
          Dan Nealschneider and
          Andrew Dalke and
          tadhurst-cdd and
          Matt Swain and
          Brian Cole and
          Samo Turk and
          Aleksandr Savelev and
          Alain Vaucher and
          Maciej Wójcikowski and
          Niels Maeder and
          Hussein Faara and
          Ichiru Take and
          Rachel Walker and
          Vincent F. Scalfani and
          Daniel Probst and
          Kazuya Ujihara and
          Axel Pahl and
          guillaume godin and
          Juuso Lehtivarjo},
title = {rdkit/rdkit: 2025\_09\_2 (Q3 2025) Release},
year = {2025},
publisher = {Zenodo},
version = {Release\_2025\_09\_2},
doi = {10.5281/zenodo.17495409},
url = {https://doi.org/10.5281/zenodo.17495409},
}

@article{Riniker2015,
   author = {Riniker, S. and Landrum, G. A.},
   title = {Better Informed Distance Geometry: Using What We Know To Improve Conformation Generation},
   journal = {J Chem Inf Model},
   volume = {55},
   number = {12},
   pages = {2562-74},
   year = {2015},
}

@article{GFN2-xTB,
author = {Bannwarth, Christoph and Ehlert, Sebastian and Grimme, Stefan},
title = {GFN2-xTB—An Accurate and Broadly Parametrized Self-Consistent Tight-Binding Quantum Chemical Method with Multipole Electrostatics and Density-Dependent Dispersion Contributions},
journal = {Journal of Chemical Theory and Computation},
volume = {15},
number = {3},
pages = {1652-1671},
year = {2019},
doi = {10.1021/acs.jctc.8b01176},
}

@misc{Gaussian16,
author={M. J. Frisch and G. W. Trucks and H. B. Schlegel and G. E. Scuseria and M. A. Robb and J. R. Cheeseman and G. Scalmani and V. Barone and G. A. Petersson and H. Nakatsuji and X. Li and M. Caricato and A. V. Marenich and J. Bloino and B. G. Janesko and R. Gomperts and B. Mennucci and H. P. Hratchian and J. V. Ortiz and A. F. Izmaylov and J. L. Sonnenberg and D. Williams-Young and F. Ding and F. Lipparini and F. Egidi and J. Goings and B. Peng and A. Petrone and T. Henderson and D. Ranasinghe and V. G. Zakrzewski and J. Gao and N. Rega and G. Zheng and W. Liang and M. Hada and M. Ehara and K. Toyota and R. Fukuda and J. Hasegawa and M. Ishida and T. Nakajima and Y. Honda and O. Kitao and H. Nakai and T. Vreven and K. Throssell and Montgomery, {Jr.}, J. A. and J. E. Peralta and F. Ogliaro and M. J. Bearpark and J. J. Heyd and E. N. Brothers and K. N. Kudin and V. N. Staroverov and T. A. Keith and R. Kobayashi and J. Normand and K. Raghavachari and A. P. Rendell and J. C. Burant and S. S. Iyengar and J. Tomasi and M. Cossi and J. M. Millam and M. Klene and C. Adamo and R. Cammi and J. W. Ochterski and R. L. Martin and K. Morokuma and O. Farkas and J. B. Foresman and D. J. Fox},
title={Gaussian˜16 {R}evision {C}.01},
year={2016},
note={Gaussian Inc. Wallingford CT}
}

@article{Yang1986,
title = {Various functionals for the kinetic energy density of an atom or molecule},
author = {Yang, Weitao and Parr, Robert G. and Lee, Chengteh},
journal = {Phys. Rev. A},
volume = {34},
issue = {6},
pages = {4586--4590},
numpages = {0},
year = {1986},
publisher = {American Physical Society},
doi = {10.1103/PhysRevA.34.4586},
url = {https://link.aps.org/doi/10.1103/PhysRevA.34.4586}
}

@article{Becke1993,
author = {Becke, Axel D.},
title = {Density‐functional thermochemistry. III. The role of exact exchange},
journal = {The Journal of Chemical Physics},
volume = {98},
number = {7},
pages = {5648-5652},
year = {1993},
month = {04}
}

@article{Becke1988,
  title = {Density-functional exchange-energy approximation with correct asymptotic behavior},
  author = {Becke, A. D.},
  journal = {Phys. Rev. A},
  volume = {38},
  issue = {6},
  pages = {3098--3100},
  numpages = {0},
  year = {1988},
  month = {Sep},
  publisher = {American Physical Society},
}

@article{Clark1983,
author = {Clark, Timothy and Chandrasekhar, Jayaraman and Spitznagel, Günther W. and Schleyer, Paul Von Ragué},
title = {Efficient diffuse function-augmented basis sets for anion calculations. III. The 3-21+G basis set for first-row elements, Li–F},
journal = {Journal of Computational Chemistry},
volume = {4},
number = {3},
pages = {294-301},
year = {1983}
}

@article{Spitznagel1987,
author = {Spitznagel, Günther W. and Clark, Timothy and von Ragué Schleyer, Paul and Hehre, Warren J.},
title = {An evaluation of the performance of diffuse function-augmented basis sets for second row elements, Na-Cl},
journal = {Journal of Computational Chemistry},
volume = {8},
number = {8},
pages = {1109-1116},
year = {1987}
}

@article{Krishnan1980,
    author = {Krishnan, R. and Binkley, J. S. and Seeger, R. and Pople, J. A.},
    title = {Self‐consistent molecular orbital methods. XX. A basis set for correlated wave functions},
    journal = {The Journal of Chemical Physics},
    volume = {72},
    number = {1},
    pages = {650-654},
    year = {1980},
}

@article{McLean1980,
    author = {McLean, A. D. and Chandler, G. S.},
    title = {Contracted Gaussian basis sets for molecular calculations. I. Second row atoms, Z=11–18},
    journal = {The Journal of Chemical Physics},
    volume = {72},
    number = {10},
    pages = {5639-5648},
    year = {1980},
}

@article{Lee1988,
  title = {Development of the Colle-Salvetti correlation-energy formula into a functional of the electron density},
  author = {Lee, Chengteh and Yang, Weitao and Parr, Robert G.},
  journal = {Phys. Rev. B},
  volume = {37},
  issue = {2},
  pages = {785--789},
  numpages = {0},
  year = {1988},
  month = {Jan},
  publisher = {American Physical Society},
  doi = {10.1103/PhysRevB.37.785},
  url = {https://link.aps.org/doi/10.1103/PhysRevB.37.785}
}

@article{Stephens1994,
author = {Stephens, P. J. and Devlin, F. J. and Chabalowski, C. F. and Frisch, M. J.},
title = {Ab Initio Calculation of Vibrational Absorption and Circular Dichroism Spectra Using Density Functional Force Fields},
journal = {The Journal of Physical Chemistry},
volume = {98},
number = {45},
pages = {11623-11627},
year = {1994},
}

\end{document}


\maketitle

\section{Model architecture comparison}
\label{sec:si_model_arch}

Before selecting the positional embedding and feedforward activation for the chemical language model, we compared five configurations in a smaller SELFIES training study. Each model had eight transformer layers and an embedding dimension of 256 and was trained on approximately one million molecules from ZINC and the Cambridge Structural Database.~\cite{tingle2023zinc,groom2016cambridge} Padding tokens were masked in the transformer but included in the loss, and the training schedule omitted learning-rate warmup. These choices differ from the full-model preparation, but were held constant across the five configurations so that their validation losses can be compared within this study. With GELU held fixed, replacing learned absolute positions with rotary position embeddings (RoPE) lowered the mean validation loss from $0.1847$ to $0.1552$ (Table~\ref{tab:si_architecture}). Among the RoPE models, SwiGLU and GEGLU gave the two lowest mean losses, $0.1446$ and $0.1452$, respectively. Their reported uncertainty ranges overlap. The comparison therefore supports the use of RoPE and SwiGLU in the larger model without resolving a performance difference between the two gated activations.

\begin{table}[ht]
\centering
\small
\begin{tabular}{lll}
\toprule
Activation & Position embedding & Final validation loss\\
\midrule
GELU & Learned absolute & $0.1847\pm0.0076$\\
GELU & RoPE & $0.1552\pm0.0023$\\
GEGLU & RoPE & $0.1452\pm0.0030$\\
SiLU & RoPE & $0.1533\pm0.0019$\\
SwiGLU & RoPE & $0.1446\pm0.0035$\\
\bottomrule
\end{tabular}
\caption{\textbf{Position embedding and activation comparison for smaller chemical language models}. Final validation loss is reported as the mean and uncertainty across six independent runs for each architecture. All models in this comparison have eight transformer layers and an embedding dimension of 256.}
\label{tab:si_architecture}
\end{table}

\FloatBarrier

\section{Additional experimental details}
\label{sec:si_original_methods}

\subsection{Common energetic material preparation}

Before the fixed-weight energetic material comparisons, all models receive one DPO training round on XPref-31K, a preference dataset constructed from AL-38K. This common preparation stage favors higher predicted detonation velocity, more aromatic rings, greater heavy atom count, retention of ring bonds, and higher oxygen balance, with relative pair weights of 1:2:2:0.5:1. Velocity is the primary property, and the other property comparisons draw from candidates selected at $p=0.5$. Ring-closure pairs favor an original ring-containing molecule over a counterpart formed by breaking a ring bond. The oxygen balance used in this stage is calculated as~\cite{elton2018applying}
\begin{equation}
\mathrm{OB}=\frac{100}{n_{\mathrm{atoms}}}
\left(n_{\mathrm O}-2n_{\mathrm C}-\frac{1}{2}n_{\mathrm H}\right),
\label{eq:si_original_oxygen_balance}
\end{equation}
where $n_{\mathrm O}$, $n_{\mathrm C}$, and $n_{\mathrm H}$ are the respective elemental atom counts and $n_{\mathrm{atoms}}$ is the total atom count. Most AL-38K molecules have negative oxygen balance, so favoring an increase generally moves candidates toward zero. A preference for proximity to zero would often select the same favorable direction in this dataset, but could produce different individual pairings. XPref-31K uses the directional comparison, while the later iterative schemas begin from this common preparation without adding new oxygen-balance pairs.

\subsection{Target-directed preference details}
\label{sec:si_adaptive_methods}

In the target-directed energetic material comparison, the performance schema favors higher predicted detonation velocity, while the stability schema favors higher predicted minimum bond dissociation enthalpy (BDE), a proxy for thermal stability. Their primary comparisons use $P-0.01(N_H-25)^2$ and $S-0.1(N_H-25)^2$, respectively, where $P$ denotes the detonation-velocity prediction, $S$ denotes the minimum-BDE prediction, and $N_H$ is heavy atom count. The terms centered at 25 heavy atoms change how molecules are ranked within the primary pairs. The meta-weights instead determine how many pairs each complete schema contributes to the training dataset. These are distinct choices: changing a meta-weight does not change which molecule is preferred within an existing pair.

The supplementary drug-like feedback-coefficient comparison uses five settings: $(\alpha,\beta)=(1,1),(-1,1),(1,0),(-1,0)$, and $(0,1)$. All five begin with equal QED and SA weights and use $(\mathrm{QED},\mathrm{SA})=(0.8,3)$ as the feedback target. The principal fixed-versus-autonomous comparison in main Fig.~\ref{fig:druglike_targets} instead begins with QED:SA weights of 1:2 and expresses the same desired SA value through $(\mathrm{QED},10-\mathrm{SA})=(0.8,7)$. The five supplementary runs thus test the feedback coefficients under the same starting weights and target definition.

\subsection{Single-score controls}
\label{sec:si_adaptive_controls}

To examine the effect of constructing pairs from one combined score rather than separate QED and SA comparisons, we include two drug-like DPO controls. Control $X$ favors values closest to 0.5 for
\begin{equation}
r_X=\mathrm{QED}-0.1\,\mathrm{SA}-0.001(N_H-20)^2,
\label{eq:si_adaptive_control_x}
\end{equation}
whereas control $Y$ favors greater values of
\begin{equation}
r_Y=-(\mathrm{QED}-0.8)^2-0.1(\mathrm{SA}-3)^2-0.001(N_H-20)^2.
\label{eq:si_adaptive_control_y}
\end{equation}
Both scores include a term that changes the ranking when heavy atom count differs from 20. Control $X$ combines QED and SA before comparing the result with 0.5, whereas control $Y$ gives its largest value when QED and SA are at 0.8 and 3, respectively, and heavy atom count is 20.

For the supplementary energetic material control, the primary comparison favors greater values of $10P+S-0.1(N_H-25)^2$. A separate aromatic-ring comparison has equal pair weight and uses candidates selected at $p=0.5$ under the primary score. This control puts the detonation-velocity and minimum-BDE predictions into one primary ranking, whereas the performance and stability schemas construct their primary pairs separately.

\section{Drug-like molecular generation}
\label{sec:si_druglike}

\begin{figure}[!htbp]
\centering
\includegraphics[width=0.95\linewidth]{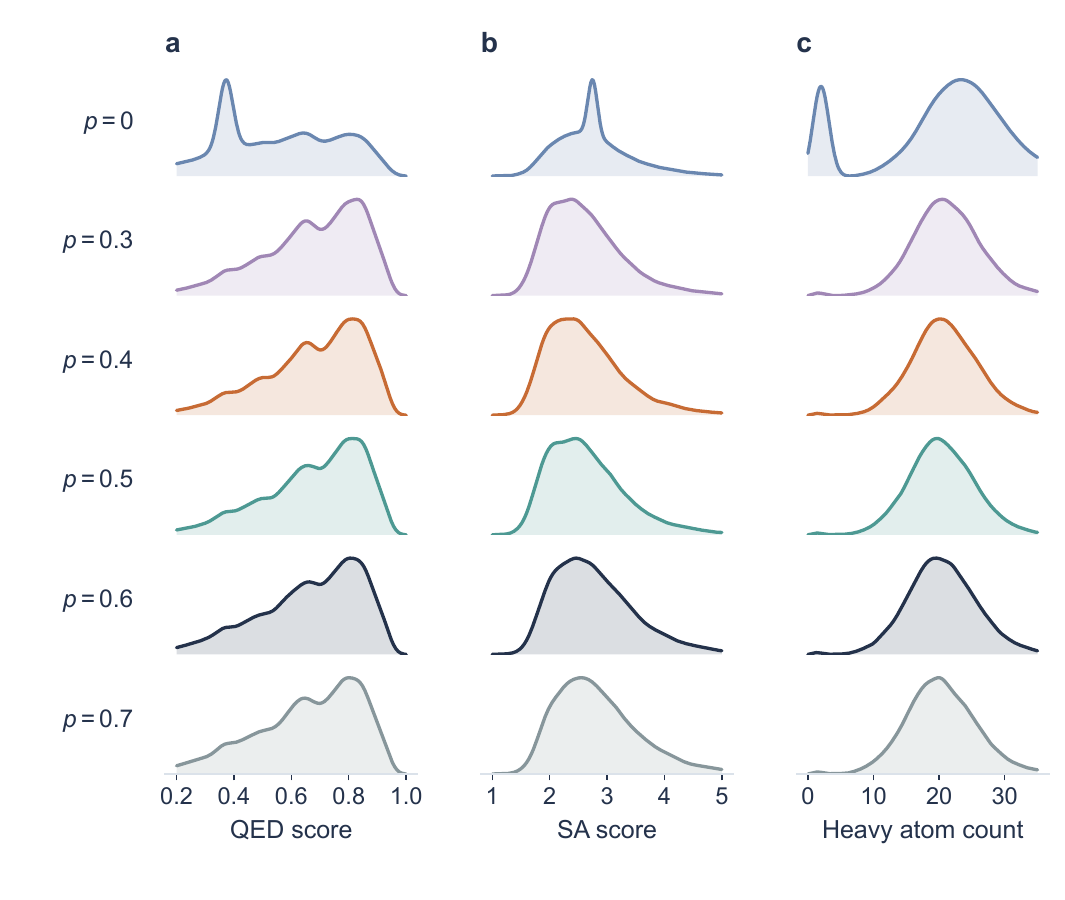}
\caption{\textbf{Effect of the primary-property percentile on drug-like molecular generation}. Final distributions of (a) the quantitative estimate of druglikeness (QED), (b) synthetic accessibility (SA) score, and (c) heavy atom count are shown for the indicated values of $p$. The schema favors higher QED, lower SA score, and greater heavy atom count with QED:SA:size weights of 1:1:2. QED pairs use all valid candidates; SA and size pairs use the fraction with more favorable QED specified by $p$. At $p=0$ all valid candidates are eligible, whereas $p=0.5$ retains the half with higher QED. Each curve is independently scaled to unit peak, so positions and shapes can be compared across rows.}
\label{fig:si_pharma_percentiles}
\end{figure}

Figure~\ref{fig:si_pharma_percentiles} provides the full QED, SA, and size distributions for the percentile comparison discussed in the main Results. The unfiltered case at $p=0$ has both the additional low-QED peak and the separate contribution from very small molecules described there. It also has a comparatively narrow SA maximum, whereas the filtered runs spread more of their distributions toward lower, more favorable SA scores. Once a positive threshold is applied, the high-QED region and the main heavy atom mode remain in similar ranges from $p=0.3$ to $p=0.7$, with more gradual changes in their shapes. The outcome therefore changes as the threshold alters both which candidates can supply secondary pairs and how many such pairs are available, even though the requested pair proportions stay fixed.

\FloatBarrier

\begin{figure}[!htbp]
\centering
\includegraphics[width=\linewidth]{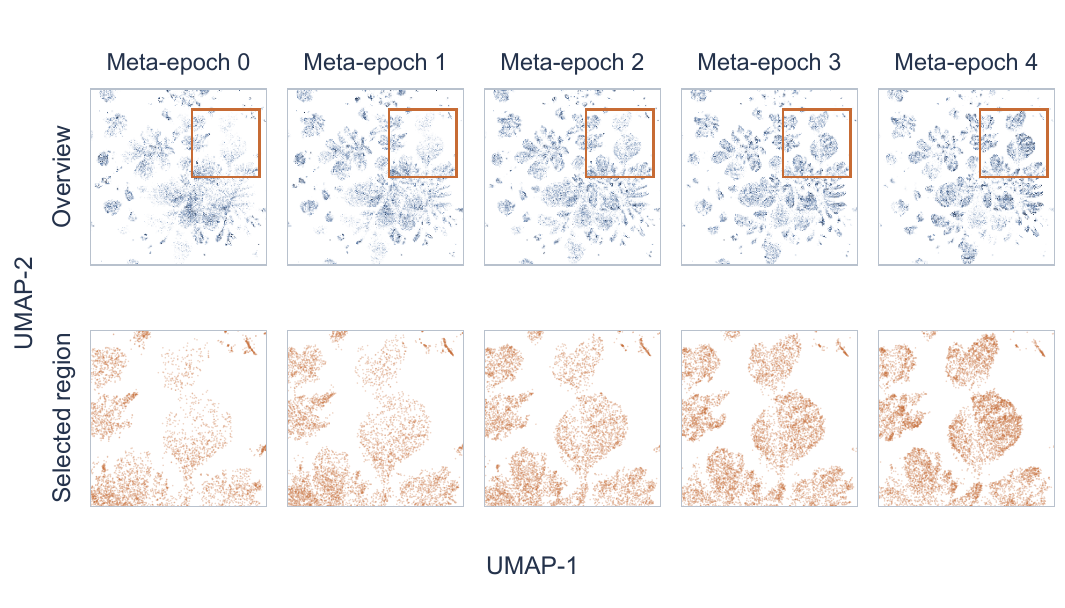}
\caption{\textbf{Molecular populations during drug-like iterative weighted-schema training}. Uniform Manifold Approximation and Projection (UMAP) views of generated molecules are shown at meta-epochs 0--4, with meta-epoch 0 preceding preference training. The upper row shows the full projection and the lower row enlarges the orange outlined region in each corresponding panel. All columns use the same projected coordinates, allowing changes in the occupied regions to be followed as the QED:SA:size schema with weights 1:1:2 is renewed.}
\label{fig:si_pharma_umap_full}
\end{figure}

We also examine how the generated molecules are distributed in a common Uniform Manifold Approximation and Projection (UMAP)~\cite{becht2019dimensionality} across meta-epochs (Fig.~\ref{fig:si_pharma_umap_full}). Several regions are already populated before preference training and remain recognizable as the model changes. The lower row enlarges the same outlined area at every stage: initially sparse parts of several clusters fill in, particularly by meta-epochs 3 and 4, while neighboring areas also gain samples. The response is visible across multiple projected molecular neighborhoods rather than as concentration in only one region. This gives a complementary view of how the model redistributes its generations as the QED, SA, and size profiles change.

\FloatBarrier

\section{Energetic material generation}
\label{sec:si_energetic}

\begin{figure}[!htbp]
\centering
\includegraphics[width=\linewidth]{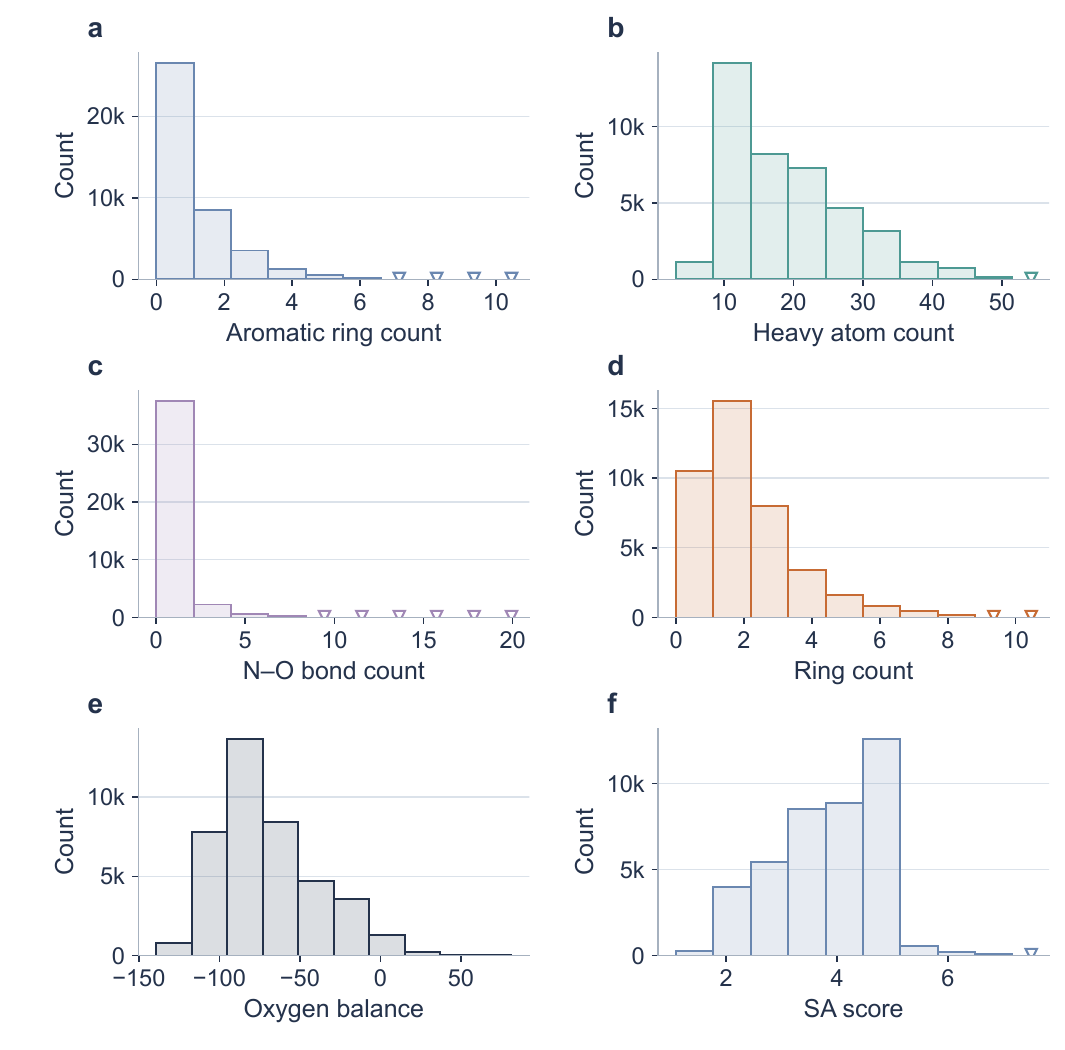}
\caption{\textbf{Molecular descriptors in the AL-38K energetic material dataset}. Histograms show (a) aromatic ring count, (b) heavy atom count, (c) N--O bond count, (d) total ring count, (e) oxygen balance, and (f) synthetic accessibility (SA) score. AL-38K supplies the energetic material fine-tuning data and the molecules used to construct the common XPref-31K preference dataset. Bar counts are approximate values recovered from the source raster plot; open downward triangles mark bins below its resolvable count scale.}
\label{fig:si_x38k}
\end{figure}

The energetic material comparisons start from a model prepared using AL-38K, whose molecular descriptors are shown in Fig.~\ref{fig:si_x38k}. Aromatic-ring and N--O bond counts are concentrated at low values, whereas heavy atom count and total ring count extend over wider ranges. The oxygen-balance histogram is concentrated at negative values, and SA scores span a broad interval. Together, these distributions show the structural and compositional range from which the common preparation pairs were drawn before the five iterative comparisons examined in the main paper.

\FloatBarrier

\section{Target-directed preference comparisons}
\label{sec:si_autonomous_results}

\subsection{Drug-like control scores and feedback coefficients}

\begin{figure}[!htbp]
\centering
\includegraphics[width=\linewidth]{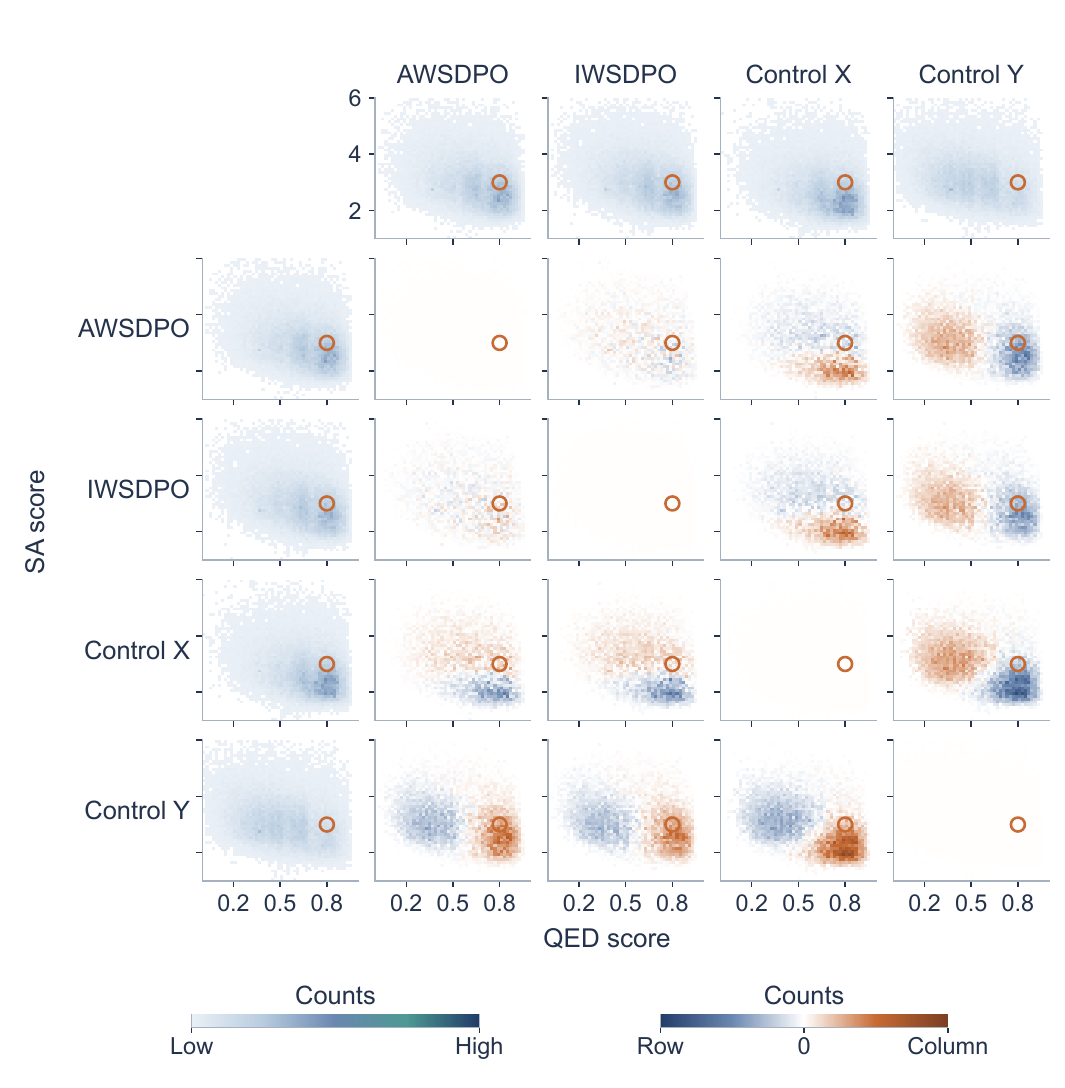}
\caption{\textbf{Drug-like distributions from weighted and single-score preferences}. The upper row and left column show final joint distributions of the quantitative estimate of druglikeness (QED) and synthetic accessibility (SA) score for autonomous weighted-schema DPO (AWSDPO), fixed iterative weighted-schema DPO (IWSDPO), and the single-score controls $X$ and $Y$. Interior panels show the column distribution minus the row distribution; blue indicates higher relative counts in the row and orange higher relative counts in the column. Open circles mark QED 0.8 and SA 3. IWSDPO and AWSDPO begin with QED:SA weights of 1:2 and use the same molecular comparisons; AWSDPO updates their relative weights with $(\alpha,\beta)=(-1,1)$. Controls $X$ and $Y$ instead rank pairs with the combined scores in Eqs.~\ref{eq:si_adaptive_control_x} and~\ref{eq:si_adaptive_control_y}. The color keys indicate relative plotted counts and differences on the recorded display scales.}
\label{fig:si_adaptive_methods}
\end{figure}

The weighted drug-like schemas construct QED and SA pairs separately. Figure~\ref{fig:si_adaptive_methods} examines what changes when one combined score instead ranks molecules for each preference pair, using controls $X$ and $Y$ defined above. The upper row and left column show the four final QED--SA distributions; in the interior panels, orange indicates greater relative representation under the column method and blue under the row method. The fixed and autonomous weighted schemas occupy much the same region, with the autonomous method giving somewhat more emphasis to high QED. Control $X$ also concentrates at high QED, but extends farther below SA 3. At 20 heavy atoms, both $(\mathrm{QED},\mathrm{SA})=(0.8,3)$ and $(0.7,2)$ give $r_X=0.5$, so its preferred score permits different balances of druglikeness and synthesizability. Control $Y$ has a maximum at the desired QED--SA pair, yet its final distribution places more relative density at lower QED than either weighted schema. The comparison shows why the position of a preferred score alone does not describe the preference data: the ordering of other molecular alternatives also determines which pairs are supplied to DPO.

\FloatBarrier

\begin{figure}[!htbp]
\centering
\includegraphics[width=\linewidth]{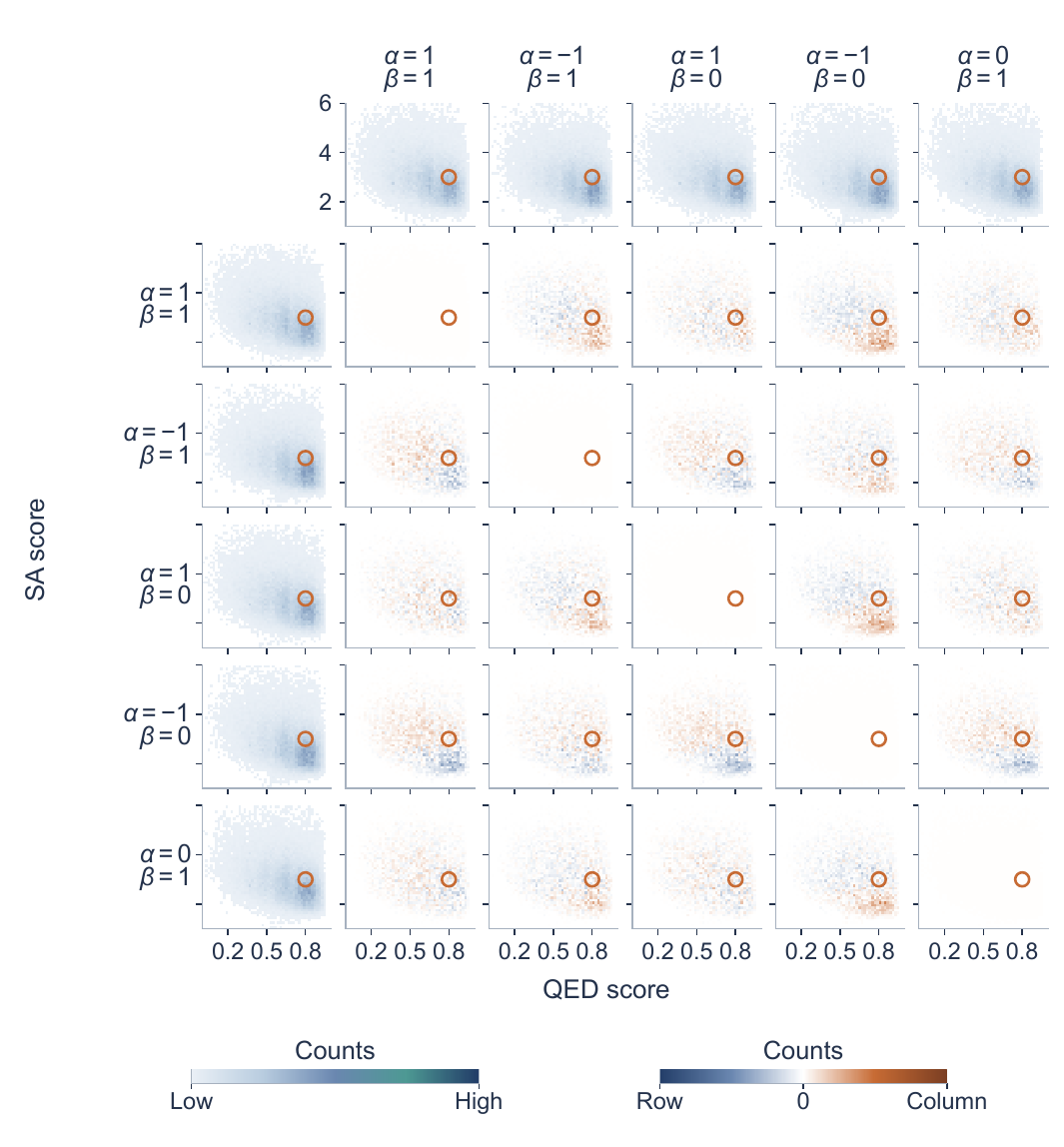}
\caption{\textbf{Effect of autonomous feedback coefficients in drug-like generation}. The upper row and left column show final QED--SA distributions for the five indicated values of the training-momentum and target-distance coefficients $(\alpha,\beta)$. Interior panels show the column distribution minus the row distribution; blue indicates higher relative counts in the row and orange higher relative counts in the column. All runs in this comparison start with equal QED and SA weights and use the untransformed targets QED 0.8 and SA 3, unlike the principal fixed-versus-autonomous comparison in Fig.~\ref{fig:druglike_targets}. Open circles mark these property values, and the color keys indicate relative counts and differences on the recorded display scales.}
\label{fig:si_adaptive_parameters}
\end{figure}

Figure~\ref{fig:si_adaptive_parameters} examines the feedback coefficients under the separate drug-like setup described above. In the weight update, setting $\beta=0$ removes the term proportional to target distance, while $(\alpha,\beta)=(0,1)$ retains that term without the training-momentum contribution. The upper row and left column show the five final QED--SA distributions, and the interior panels reveal where changing these coefficients raises or lowers relative counts. All five runs concentrate in broadly overlapping high-QED regions, with much of their SA response between approximately 2 and 3. The differences are localized within that shared region, rather than moving the generated molecules into separate parts of the plotted property plane. Because these runs begin with the same equal weights and direct SA feedback target, the matrix shows how the coefficient choice changes which QED--SA combinations are sampled more frequently under that setup.

\FloatBarrier

\subsection{Energetic material composite-score control}

\begin{figure}[!htbp]
\centering
\includegraphics[width=\linewidth]{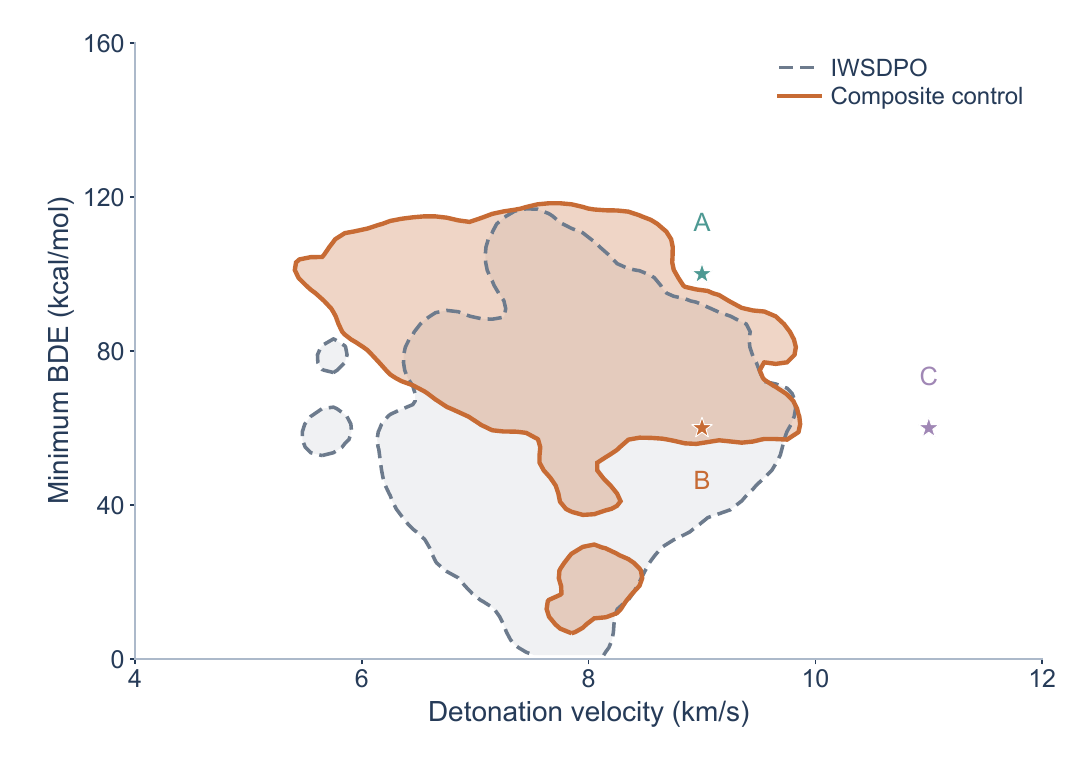}
\caption{\textbf{Composite-score comparison for target-directed energetic material generation}. The filled contours show the same estimated-density level in the final joint distributions of predicted detonation velocity (performance axis) and minimum bond dissociation enthalpy (BDE; stability axis) for fixed iterative weighted-schema DPO (dashed gray) and a composite-score control (solid orange). Detonation velocity is in km/s and minimum BDE in kcal/mol. IWSDPO combines the performance and stability schemas with fixed meta-weights of 1.5:1. The control ranks primary pairs using one score that combines the detonation-velocity and minimum-BDE predictions with a heavy atom term, and adds a separate aromatic-ring comparison of equal pair weight at $p=0.5$ (Supplementary Section~\ref{sec:si_adaptive_controls}). Stars mark the plotted target pairs A = (9 km/s, 100 kcal/mol), B = (9 km/s, 60 kcal/mol), and C = (11 km/s, 60 kcal/mol) for reference; these targets do not update the control.}
\label{fig:si_energetic_composite}
\end{figure}

The energetic material composite control asks a related question: how does the final joint distribution of predicted detonation velocity and minimum BDE change when one primary score combines those properties before pairs are chosen? Figure~\ref{fig:si_energetic_composite} compares this control with fixed-weight IWSDPO, which constructs primary pairs in separate performance and stability schemas. The solid composite-score contour reaches higher minimum BDE at comparable detonation velocities than the dashed two-schema contour over part of the property plane, while the high-density regions they mark overlap substantially. The stars mark target combinations of these two properties used by the autonomous runs in main Fig.~\ref{fig:energetic_targets}. Neither fixed-weight comparison updates its weights toward those stars, so they provide common coordinates for reading how the two pair-construction rules shape the final distributions.

\bibliographystyle{achemso}
\bibliography{refs}